\documentclass[
    10pt,
    aps,
    prd,
    superscriptaddress,
    twocolumn,              
    nofootinbib,
    showpacs,
    nobibnotes,
    longbibliography,
    floatfix,
]{revtex4-2}

\usepackage{journals}
\usepackage{graphicx}
\usepackage{hyperref}
\usepackage{amsmath}
\usepackage{booktabs}
\usepackage{siunitx}
\usepackage{cleveref}
\crefname{table}{Tab.}{Tabs.}
\crefname{section}{App.}{Apps.}

\usepackage{multirow}

\usepackage[table]{xcolor}
\newcommand{\yes}[1]{\cellcolor{green!25}{#1}}
\newcommand{\no}{\cellcolor{red!25}{N/A}}

\newcommand{\orcid}[1]{\href{https://orcid.org/#1}{\includegraphics[width=10pt]{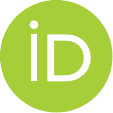}}}
\newcommand{\etal}{\emph{et al.}}

\definecolor{darkgreen}{rgb}{0.0,0.6,0}

\begin{document}

\title{Higher-$m$ $f$-mode Oscillations of Rapidly Rotating Neutron Stars in Full General Relativity}

\author{Christian J. Kr\"uger \orcid{0000-0003-2672-2055}}
    \email{chr.krueger@uni-tuebingen.de}
    \affiliation{Theoretical Astrophysics, IAAT, University of T\"ubingen, 72076 T\"ubingen, Germany}

\date{\today}

\begin{abstract}
We present a comprehensive study of nonaxisymmetric $f$-mode oscillations in rapidly rotating neutron stars in full general relativity and present several asteroseismological relations. Using our time-domain code, which evolves both fluid and spacetime degrees of freedom without approximations, we compute $f$-mode frequencies for azimuthal indices $m = \pm 2, \ldots, \pm 6$ across a large set of equilibrium stellar models. The dataset comprises 2114 neutron-star configurations based on six realistic equations of state and spans sequences of constant central density, constant gravitational mass, and constant baryon mass from the nonrotating limit to the mass-shedding threshold. We extract a total of 11442 mode frequencies from the time evolutions.

We reassess previously proposed asteroseismological relations for the quadrupolar $f$-mode and extend their validity to higher $|m|$. We also generalise a previously proposed universal relation by including quadratic terms in the effective compactness~$\eta$, which improves the predictive accuracy. In addition, we introduce a new universal relation based on the rotational parameter $T/|W|$ and use it to estimate the onset of the CFS instability in terms of this quantity. The sequence-based relations reproduce the data with root-mean-square errors below 9\%; those based on $\Omega/\Omega_K$ are valid up to 0.9\,$\Omega_K$. We supply coefficients for all three types of stellar sequences examined, for up to $|m|=5$ as universal relations and for $|m|=6$, based on a single equation of state, as indicative values. The proposed asteroseismological relations are relevant to many stages of a neutron star's life and may be used in inference codes or in phenomenological waveform modeling among other applications.
\end{abstract}

\maketitle

\section{Introduction}

Neutron stars (NSs) offer a unique laboratory for probing matter under physical conditions far beyond the reach of terrestrial experiments; their cores are believed to reach densities exceeding nuclear saturation density \cite{Shapiro:1983du}. Owing to their extreme compactness and correspondingly strong gravitational fields, an accurate description of NSs requires the framework of full general relativity. The internal composition of neutron stars is described by an equation of state, which must be specified when solving the Einstein equations, and is, hitherto, subject to substantial uncertainties in the high-density regime. Constraining the nuclear equation of state is therefore a crucial challenge of the astrophysics community at the present time.

Observations of millisecond pulsars demonstrate that neutron stars can rotate at several hundred times per second \cite{1982Natur.300..615B, 2006Sci...311.1901H, 1991PhR...203....1B}, placing them among the fastest-spinning compact objects in the universe. Post-merger remnants are likewise expected to reach extreme rotation rates \cite{2000ApJ...528L..29B, 2005PhRvD..71h4021S, 2017RPPh...80i6901B}. At such high rotation rates, centrifugal forces lead to substantial deviations from spherical symmetry and the high rotation has a profound influence on the star’s oscillation spectrum: mode frequencies shift, additional rotation-induced modes appear, and nonaxisymmetric modes may become unstable through the Chandrasekhar–Friedman–Schutz (CFS) mechanism \cite{1970PhRvL..24..611C, 1975ApJ...199L.157F, 1978ApJ...222..281F}.

A promising avenue for probing neutron-star structure is asteroseismology, i.e., the study of oscillation modes and their imprints on observable signals in the electro-magnetic or gravitational-wave spectrum. The spectrum of a neutron star is rich \cite{1999LRR.....2....2K}, and mode frequencies and damping times depend sensitively on the star’s bulk properties, including its mass, radius, and moment of inertia. Among all fluid modes, the fundamental $f$-mode is expected to be the strongest emitter of gravitational waves and is widely regarded as the most promising candidate for future detection \cite{2011GReGr..43..409A}. The $f$-mode has therefore been the focus of extensive research (see, e.g., Refs. \cite{1941MNRAS.101..367C, 1967ApJ...149..591T, 1983ApJS...53...73L, 2008PhRvD..78f4063G, 2025PhRvD.111h3024G}) and can be excited in a variety of astrophysical scenarios, such as tidal interactions in close binary systems \cite{2017ApJ...837...67C, 2019PhRvD.100b1501S, 2025PhRvL.135n1403K}, in binary neutron star remnants \cite{2011MNRAS.418..427S, 2015PhRvD..92j4040D, 2025MNRAS.544.2401B}, core-collapse supernovae \cite{2018MNRAS.474.5272T, 2023PhRvD.107j3015V, 2023MNRAS.523.2236R}, or as a result of pulsar glitches \cite{2015MNRAS.446..865K, 2020PhRvD.101j3009H, 2023MNRAS.518.4322Y, 2024PhRvD.109h3006W}. This diversity of excitation channels makes the $f$-mode an ideal target for gravitational-wave asteroseismology and motivates the detailed study of its behaviour in rapidly rotating neutron stars and possible universal relations.

An especially powerful tool in neutron star seismology are universal relations; these are empirical correlations that depend only weakly, if at all, on the nuclear EoS. Such relations enable the inference of stellar parameters from neutron star observables, known as the so-called ``inverse problem'' \cite{2001MNRAS.320..307K}, without requiring detailed knowledge of the high-density microphysics and therefore play a central role in gravitational-wave asteroseismology \cite{1998MNRAS.299.1059A, 2011PhRvD..83f4031G, 2020NatCo..11.2553P}. It is well known that the $f$-mode frequency obeys strong correlations to various other neutron star bulk quantities in non-rotating stars~\cite{1998MNRAS.299.1059A, 2010ApJ...714.1234L, 2014PhRvD..90l4023C}, and its frequency in rapidly rotating stars has also been parameterised in terms of other bulk quantities~\cite{2008PhRvD..78f4063G, 2013PhRvD..88d4052D, 2015PhRvD..92l4004D}. In particular, Refs. \cite{2013PhRvD..88d4052D, 2015PhRvD..92l4004D} were notable exceptions in considering higher azimuthal indices $m$ (however, only in the Cowling approximation), while our previous fully general-relativistic work \cite{2020PhRvL.125k1106K} (along with many other works) established universal relations for the quadrupolar ($l=|m|=2$) mode only. More recently, Ref.~\cite{2021PhRvR...3c3129S} emphasized the need for relations covering higher $|m|$ in full general relativity. In the present study, we meet this need by extending the relations up to $|m| = 6$ (with indicative fits only for $|m|=6$), employing a substantially larger and more diverse set of equilibrium models to improve robustness. Further, we provide fitting coefficients not only for selected sequences of neutron stars but systematically for all types of sequence for each proposed parametrisation. In addition, we introduce a new universal relation based on the rotational parameter $T/|W|$.

The paper is organised as follows. We begin in Sec.~\ref{sec:methods} by summarising the mathematical formulation and numerical methods underlying our study. Section~\ref{sec:parallel} discusses how we parallelised our code to efficiently evolve a large set of neutron star models, whose properties are detailed in Sec.~\ref{sec:dataset}. In Sec.~\ref{sec:results}, we present a series of fitting formulae that capture the dependence of the $f$-mode frequency on different rotational parameters. We conclude in Sec.~\ref{sec:discussion} with a discussion of our findings and an outlook for future work. While some fitting coefficients are included in Sec.~\ref{sec:results}, the majority of the tables is provided in \cref{app:fit-OmegaK,app:fit-sigma0,app:fit-TW_comov,app:fit-TW_inert}.

Unless noted otherwise, we employ units in which $c = G = M_\odot = 1$.

\section{Methods}
\label{sec:methods}

The mathematical formulation of the problem and the technical description of the time evolution code we developed, along with convergence tests, are laid out along with all relevant details in Ref.~\cite{2020PhRvD.102f4026K}; nonetheless, we repeat the fundamentals here for completeness.

We work with the Einstein equations along with the law for the conservation of energy-momentum,
\begin{equation}
    G_{\mu\nu} = 8\pi T_{\mu\nu}
    \quad\text{and}\quad
    \nabla_\mu T^{\mu\nu} = 0.
    \label{eq:Einstein}
\end{equation}
We restrict ourselves to the study of small perturbations around equilibrium configurations which allows us to linearize Eq. \eqref{eq:Einstein}. The stationary and axisymmetric background configuration is described in quasi-isotropic coordinates of the form
\begin{align}
    ds^2 & = - e^{2\nu} dt^2 + e^{2\psi} r^2 \sin^2 \theta
             (d\varphi - \omega dt)^2 \nonumber \\
         & \qquad + e^{2\mu} (dr^2 + r^2 d\theta^2),
           \label{eq:metric}
\end{align}
and the neutron star is modelled as a perfect fluid for which the corresponding energy-momentum tensor  takes the form
\begin{equation}
    T^{\mu\nu} = (\epsilon + p) u^\mu u^\nu + p g^{\mu\nu},
    \label{eq:Energy-Momentum}
\end{equation}
where $\epsilon$ is the energy density, $p$ is the pressure, and $u^\mu$ is the 4-velocity of the fluid. We generate equilibrium configurations of uniformly rotating neutron stars by means of the \texttt{rns}-code \cite{1995ApJ...444..306S, rnscode}. 

The fluid perturbations that are evolved in time consist of four selected components of the perturbed energy-momentum tensor. In addition, two auxiliary quantities are included, which are algebraically related to these components. In particular, we decompose the perturbed energy-momentum tensor $\delta T^{\mu\nu}$ as
\begin{align}
    \delta T^{\mu\nu} = \delta T^{\mu\nu}_{\rm C} - p h^{\mu\nu},
\end{align}
where $\delta T^{\mu\nu}_{\rm C}$ denotes the portion of the perturbed energy-momentum tensor independent of metric perturbations (i.e., the same expression as observed in the Cowling approximation). This can be expressed as
\begin{align}
    \delta T^{\mu\nu}_{\rm C} = (\delta\epsilon + \delta p) u^\mu u^\nu + (\epsilon+p) (\delta u^\mu u^\nu + u^\mu \delta u^\nu) + \delta p g^{\mu\nu}.
\end{align}

To simplify notation, we introduce the components $Q_1, \ldots, Q_6$ as shortcuts for the elements of $\delta T^{\mu\nu}_{\rm C}$. Using the previous expression, four of these components can be written in terms of the others:
\begin{equation}
\begingroup
\renewcommand{\arraystretch}{1.3}
    \delta T^{\mu\nu}_{\mathrm{C}}
    =
    \begin{pmatrix}
    Q_1                       & *          & *                 & *   \\
    Q_3                       & Q_6        & *                 & *   \\
    \frac{1}{r} Q_4           & 0          & \frac{1}{r^2} Q_6 & *   \\
    \frac{1}{r\sin\theta} Q_2 & \Omega Q_3 & \frac{\Omega}{r} Q_4        & \frac{1}{r^2 \sin^2\theta} Q_5
    \end{pmatrix},
\endgroup
\end{equation}
where a star ``$*$'' indicates a component determined by symmetry. Moreover, using the relation $\delta p = c_s^2 \delta \epsilon$, it can also be shown that $Q_5$ and $Q_6$ are not independent but can be expressed as linear combinations of $Q_1, \ldots, Q_4$ and the spacetime perturbations.

For the spacetime perturbations, we evolve all ten components of the perturbed metric in the Hilbert gauge. While this choice prevents eliminating any metric variable, it yields numerically well-behaved wave-like evolution equations (see Ref.~\cite{2020PhRvD.102f4026K} for details). 

We assume a harmonic azimuthal dependence, $\tilde{Q}(t,r,\theta,\varphi) = Q(t,r,\theta) e^{i m \varphi}$, for all perturbation variables. Hence, the counter-rotating (potentially unstable) $f$-mode has $m>0$, while the co-rotating (stable) mode has $m<0$. Due to symmetry of the perturbation equations with respect to complex conjugation, a simulation performed for a chosen $m$ simultaneously contains the solution for $-m$ \cite{krueger_diplomarbeit_2009}.

Spatial derivatives are discretised using second-order central finite differences, while time integration is performed with a third-order Runge-Kutta (RK3) scheme. The computational grid consists of $3120 \times 50$ points in $(r,\theta)$. The large number of radial grid points ensures that waves can propagate far from the star before reflecting off the outer boundary, thereby delaying spurious back-scattering and preventing contamination of the extracted time signal.

The $f$-mode frequencies are obtained from the time series of the perturbation variables by performing a Fourier transform using routines from the GSL library \cite{gsl}. A Hann window is applied to mitigate spectral leakage. Typical evolutions span 10--15\,ms, corresponding to a Fourier bin width of 67--100\,Hz. We locate the peaks more precisely by fitting parabolas to them and estimate an uncertainty of less than 10 Hz.

\section{Code Parallelisation}
\label{sec:parallel}

The perturbation equations, along with their derivation, have been discussed in detail in Ref.~\cite{2020PhRvD.102f4026K}, where various code tests and accuracy checks are also presented. Here, we summarise a few technical aspects relevant to the parallelisation of this code.

The time evolution is parallelised using a one-dimensional domain decomposition employing the Message Passing Interface (MPI). Our typical simulations run on a grid that consists of $3120 \times 50$ points in the radial and polar direction, respectively. For parallel execution, the grid is decomposed along the radial coordinate, resulting in non-overlapping radial sub-domains. Each MPI rank evolves one such radial segment while retaining the full polar extent. The decomposition is static, i.e. the number and size of the slices are fixed throughout the evolution and depend only on the specified number of MPI processes.

Static decomposition is well suited to this problem because each slice contains essentially the same number of grid points and requires nearly identical computational work. In the interior of the star, fluid perturbations must be evolved in addition to the spacetime variables, but the fluid evolution system is considerably smaller: it contains fewer variables and its equations are shorter and computationally cheaper than those governing the spacetime dynamics. Consequently, the additional workload associated with the fluid sector introduces only a small imbalance between slices. This imbalance is negligible compared to the implementation effort that would be required to dynamically redistribute slices, and we therefore do not attempt any form of load balancing beyond the static partitioning (see also the code efficiency discussed at the end of this section).

Each sub-domain contains two radial ghost layers on both sides (with the exception of the first and last sub-domain at the radial boundaries). While a single layer would suffice for the finite-difference stencils, the stellar surface cuts diagonally across the $(r, \theta)$ grid and may intersect a sub-domain boundary in such a way that a second layer is needed to preserve stencil completeness. Ghost-zone communication exchanges raw grid values without any interpolation, and the communication pattern is arranged so that the parallel and serial codes produce bitwise-identical results at all grid points. Thus, the parallelisation introduces no numerical differences compared to the serial scheme.

We employ a third-order Runge-Kutta (RK3) method for the time integration, and inter-domain communication takes place at each intermediate RK stage. The communication is performed using blocking MPI operations, requiring all ranks to synchronise during each exchange. Given the small communication volume and the quite evenly distributed computational expense, this results only in negligible overhead.

The parallel performance of the code is excellent. On BinAC1, each node provides 28 physical CPU cores. Running one MPI process per core reduces the wall-clock time from approximately 50--70 CPU-hours in serial execution to about 2--3 hours in parallel, demonstrating near-ideal strong scaling on a single node. 

\begin{figure}
    \centering
    \includegraphics[width=1\linewidth]{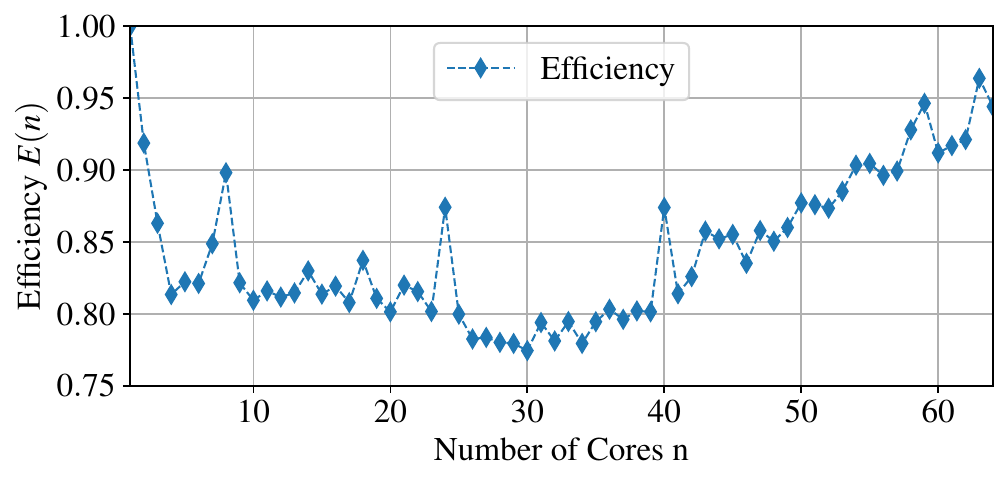}
    \caption{Efficiency of the code vs. the number of CPUs used.}
    \label{fig:scale-test}
\end{figure}

Figure~\ref{fig:scale-test} shows the parallel efficiency $E(n)$ as a function of the number of cores $n$, defined as $E(n) := T(1) / (n\,T(n))$ where $T(n)$ denotes the wall-clock time of the code when run on $n$ cores. Owing to the node-internal NUMA architecture, the efficiency is reduced to approximately $80$--$90\%$ when only a subset of the available cores on a node is used, while it increases to about $95\%$ when the full node is populated. The local maxima observed at 8, 24, and 40 cores likewise reflect details of the node architecture rather than algorithmic limitations. We note that the scaling tests presented here were carried out on the more recent BinAC2 cluster, which provides 64 cores per node, whereas all production simulations reported in this work were performed on the earlier (retired as of summer 2025) BinAC1 system with 28 cores per node.

\section{Data Set}
\label{sec:dataset}

An equation of state (EoS) specifies the relation between pressure and energy density. For this study we employ piecewise-polytropic approximations \cite{2009PhRvD..79l4032R} to six widely used tabulated EoSs (APR4 \cite{1998PhRvC..58.1804A}, H4 \cite{2006PhRvD..73b4021L}, MPA1 \cite{1987PhLB..199..469M}, MS1 \cite{1996NuPhA.606..508M}, SLy \cite{2001A&A...380..151D}, and WFF1 \cite{1988PhRvC..38.1010W}) in order to explore a representative range of realistic neutron star models. The resulting nonrotating stellar models span gravitational masses of $M \in [1.13, 2.19]\,M_\odot$. While current astrophysical constraints inform our selection, our primary aim is to cover a broad region of the parameter space so as to assess the robustness of potential universal relations.

In order to investigate the behavior of higher-$m$ $f$-modes in rapidly rotating neutron stars, we construct an extensive set of equilibrium background models, extending the data set of our earlier work \cite{2020PhRvD.102f4026K, 2020PhRvL.125k1106K}. The stellar models are organised into three distinct one-parameter sequences that span the rotation range from the nonrotating limit $\Omega = 0$ up to the mass-shedding (Kepler) limit $\Omega = \Omega_K$. (i) Constant central energy density $\epsilon_c$: These sequences are generated by fixing the central energy density and decreasing the axis ratio $r_p/r_e$. They are computationally efficient to construct since intermediate members of such a sequence will necessarily be constructed while iterating for the Keplerian model. These sequences also have historically served as a convenient foundation for identifying approximate universal relations \cite{2008PhRvD..78f4063G, 2013PhRvD..88d4052D, 2022ApJ...934..139K, 2023PhRvD.108l4056K, 2026MNRAS.551g1522K}. (ii) Constant gravitational mass $M$: in the $M$-$R$ plane these form horizontal tracks. Using $M$ as the control parameter is appealing because it is a bulk quantity that is, at least in principle, observationally accessible. (iii) Constant baryon mass $M_0$ or ``evolutionary'' sequences \cite{1992ApJ...398..203C}: these trace the spin-down path of isolated neutron stars, since $M_0$ is conserved during secular evolution.

\begin{figure}
    \centering
    \includegraphics[width=1.0\linewidth]{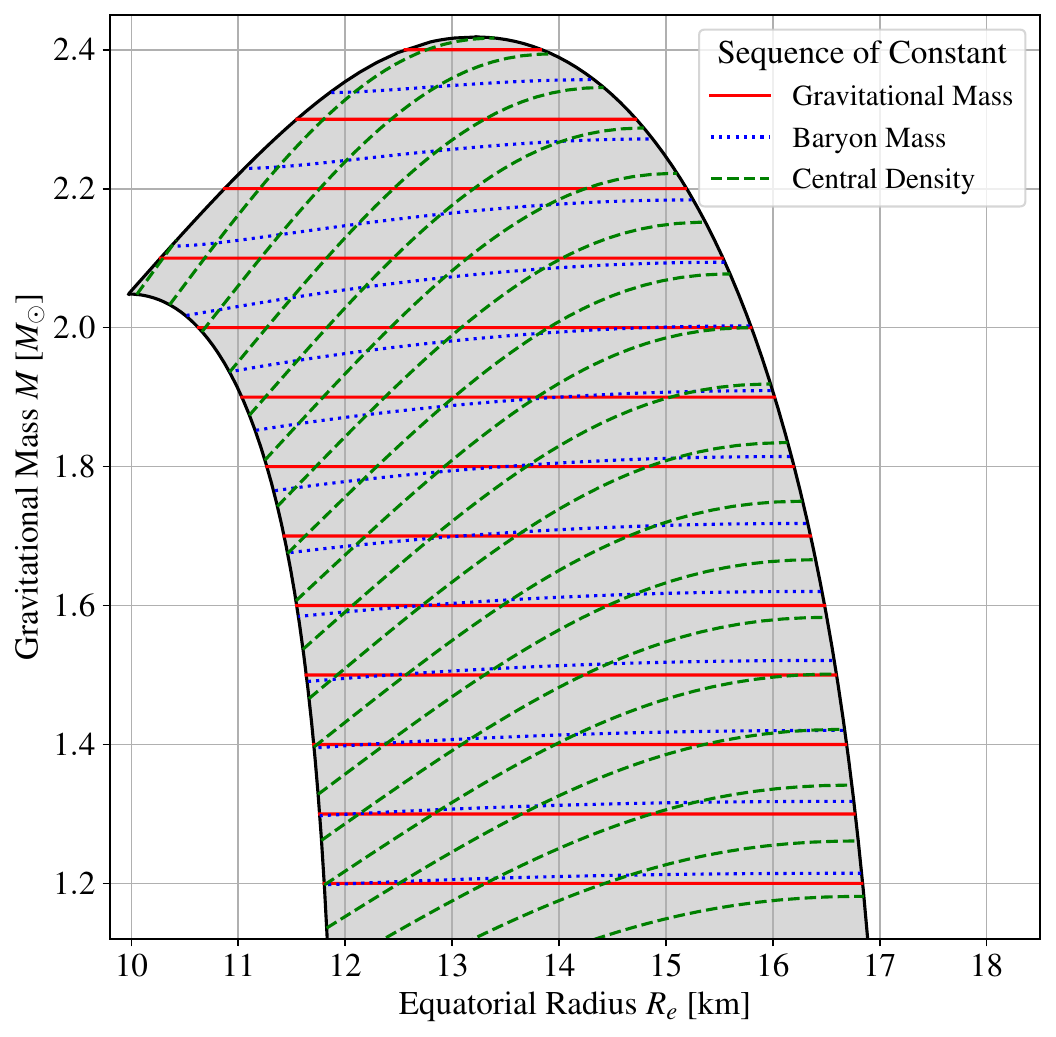}
    \caption{Mass–radius diagram for the SLy equation of state illustrating the region of physically allowed rotating neutron-star configurations. The domain is bounded by the nonrotating mass–radius curve (left), the Kepler limit (right), and the onset of quasi-radial instability (upper left). The three types of sequences (constant $\epsilon_c$, constant $M$, and constant $M_0$) are shown in different colours.}
    \label{fig:m-r-sequences}
\end{figure}

We qualitatively illustrate the three types of sequences in the $M$–$R_e$ plane in Fig.~\ref{fig:m-r-sequences}. (The sequences shown in the figure serve only as an illustration and are not specific sequences present in our dataset.) The physically admissible region is bounded on the left by the standard nonrotating mass–radius curve, on the right by the Kepler (mass-shedding) limit, and at the upper left by the onset of quasi-radial instability. Lines of constant gravitational mass and constant baryon mass lie close to each other and differ only marginally in slope at low masses but show somewhat larger deviation at large masses, whereas sequences of fixed central energy density exhibit a significantly steeper trajectory. Some constant-mass sequences do not intersect the nonrotating branch; these correspond to supramassive configurations. In contrast, each constant–central-density sequence possesses a nonrotating member, although for low $\epsilon_c$ such stars may fall below astrophysically plausible mass ranges.

Across all six EoSs, the full dataset comprises 36 sequences of constant $\epsilon_c$ (encompassing 594 individual stellar models), 40 sequences of fixed $M$ (611 models), and 62 evolutionary sequences (909 models), for a total of 2114 neutron-star models. This dataset substantially extends that of our previous study and provides a denser coverage of the parameter space relevant for rapidly rotating neutron stars.

To compute the oscillation properties of these models, we evolve linear perturbations in the time-domain following the methodology outlined in Sec.~\ref{sec:methods} and described in detail in Ref.~\cite{2020PhRvD.102f4026K}. For each stellar model, the perturbation equations are solved in full general relativity for five different values of $m$, and the resulting time series are Fourier-analysed to extract the mode frequencies.

From the 2114 background models we extract a total of 11442 $f$-mode frequencies for azimuthal indices $m = \pm 2, \ldots, \pm 6$. The distribution of available frequencies is not uniform across $m$ or compactness. We face numerical issues for larger values of $|m|$ or when evolving heavier neutron star models or those constructed using a soft equation of state; we were not able to extract $f$-mode frequencies from each simulation. Furthermore, frequencies from the potentially unstable branch are slightly underrepresented around the neutral point: they naturally require significantly longer evolutions, which were not always feasible.

Automated frequency extraction proved largely infeasible. Spectra of rotating stars contain several competing mode families: $i$-modes near the unstable $f$-mode and counter-rotating $p$-modes near the stable $f$-mode. Additionally, artificial viscosity may broaden the peaks considerably, which implies that not all individual peaks can be reliably resolved. Each time series and its Fourier transform therefore had to be examined manually. In light of these complications, a uniformly processed dataset of more than $10^4$ frequencies represents a substantial computational and manual effort.

Overall we evolved 2114 neutron-star models, each for all five values of $|m|$, and in many cases for multiple choices of artificial viscosity. With an average cost of roughly 50 CPU-hours per evolution, this corresponds to at least 500,000 CPU-hours, and the actual total is considerably larger due to the additional runs with viscosity variations.

\section{Results}
\label{sec:results}

We begin by revisiting the universal relations proposed in Ref.~\cite{2020PhRvL.125k1106K} for the quadrupolar $f$-mode and extend them to higher azimuthal indices $m$. While the overall functional form of the relations is retained, the coefficients are recalibrated for each value of $m$. For one of the previously proposed expressions, we introduce an additional term that significantly improves its predictive accuracy. Moreover, we complement these refinements with a new universal relation based on the rotational parameter~$T/|W|$.

\begin{table*}[t]
    \centering
    \small
    \setlength{\tabcolsep}{8pt}
    \renewcommand{\arraystretch}{1.15}

    \caption{Overview of the 36 possible combinations of  sequence type (central energy density $\epsilon_c$, gravitational mass $M$, baryon mass $M_0$), parametrisation of the function ($\Omega/\sigma_0$, $\Omega/\Omega_K$, $T/|W|$), observation frame (inertial or comoving) and branch (stable or potentially unstable). The last two factors are abbreviated as IS = inertial frame+stable, IU = inertial frame+unstable, CS = comoving–stable, CU = comoving–unstable. Each entry indicates the table where the corresponding fitting coefficients can be found, or ``N/A'' if the universality is not sufficiently tight to justify a universal relation. In all coefficient tables, values for $|m|=6$ are given in parentheses, as they are based on the EoS H4 only.}
    \label{tab:overview}

    \begin{tabular}{llcccc}
    \toprule
    Sequence & $x$-value & IU & IS & CU & CS \\
    \midrule

    \multirow{3}{*}{$\epsilon_c$}
    & $\Omega/\sigma_0$   & \yes{\ref{tab:fit_eps_c_sigma0_inert_u}} & \yes{\ref{tab:fit_eps_c_sigma0_inert_s}} & \no & \no \\
    & $\Omega/\Omega_K$   & \no & \no & \yes{\ref{tab:fit_eps_c_OmegaK_comov_u}}  & \yes{\ref{tab:fit_eps_c_OmegaK_comov_s}} \\
    & $T/|W|$               & \yes{\ref{tab:fit_eps_c_TW_inert_u}} & \yes{\ref{tab:fit_eps_c_TW_inert_s}} & \no & \yes{\ref{tab:fit_eps_c_TW_comov_s}} \\
    \midrule

    \multirow{3}{*}{$M$}
    & $\Omega/\sigma_0$   & \yes{\ref{tab:fit_M_sigma0_inert_u}} & \yes{\ref{tab:fit_M_sigma0_inert_s}} & \no & \no \\
    & $\Omega/\Omega_K$   & \no & \no & \yes{\ref{tab:fit_M_OmegaK_comov_u}} & \yes{\ref{tab:fit_M_OmegaK_comov_s}} \\
    & $T/|W|$               & \yes{\ref{tab:fit_M_TW_inert_u}} & \yes{\ref{tab:fit_M_TW_inert_s}} & \no & \yes{\ref{tab:fit_M_TW_comov_s}} \\
    \midrule

    \multirow{3}{*}{$M_0$}
    & $\Omega/\sigma_0$   & \yes{\ref{tab:fit_Mo_sigma0_inert_u}} & \yes{\ref{tab:fit_Mo_sigma0_inert_s}} & \no & \no \\
    & $\Omega/\Omega_K$   & \no & \no & \yes{\ref{tab:fit_Mo_OmegaK_comov_u}} & \yes{\ref{tab:fit_Mo_OmegaK_comov_s}} \\
    & $T/|W|$               & \yes{\ref{tab:fit_Mo_TW_inert_u}} & \yes{\ref{tab:fit_Mo_TW_inert_s}} & \no & \yes{\ref{tab:fit_Mo_TW_comov_s}} \\

    \bottomrule
    \end{tabular}

\end{table*}

In this section, we propose several sequence-dependent universal relations of quadratic order. We tested whether extending these expressions with a cubic term would lead to a meaningful improvement in accuracy. While a slight reduction in residuals is indeed observed, the gain is marginal and does not justify the added complexity. For this reason, we retain the quadratic forms as the most efficient representation.

Relations normalised by $\sigma_0$ can only be applied to sequences with a nonrotating member. Supramassive sequences are therefore excluded from these fits, which use 9812 of the 11442 frequencies; the sequence-free fit involving $\eta$ uses the full data set.

For $|m|=6$, frequencies could only be extracted for the EoS H4. The corresponding coefficients, shown in parentheses, therefore do not test EoS independence and should not be regarded as universal relations.

For the sake of clarity, we will use upper indices ``s'' and ``u'' on the coefficients of our models to distinguish between the \textbf{s}table (co-rotating) and the potentially \textbf{u}nstable (counter-rotating) branch of the $f$-mode. Table~\ref{tab:overview} summarises the possible combinations of fitting functions and indicates where the corresponding coefficients can be found.

\subsection{Frequencies as a function of \texorpdfstring{$\Omega/\sigma_0$}{Omega/sigma0} in the inertial frame}
\label{ssec:sigma0}

We begin by examining the $f$-mode frequency $\sigma_\mathrm{i}$ in the inertial frame, normalized by the frequency of the corresponding nonrotating star, $\sigma_0$, as a function of the dimensionless rotation rate $\Omega/\sigma_0$. Here and in the following, $\Omega$ is measured in rad/ms and $\sigma_0$ in kHz. Although the example sequences shown here use constant central density, the same trends hold for sequences of constant gravitational mass or constant baryon mass.

The normalized frequencies for both branches can be described accurately using a simple quadratic model, identical in functional form to that employed in the prior study~\cite{2020PhRvL.125k1106K},
\begin{align}
    \frac{\sigma_\mathrm{i}}{\sigma_0}
        = 1
        + a_1 \left( \frac{\Omega}{\sigma_0} \right)
        + a_2 \left( \frac{\Omega}{\sigma_0} \right)^2 .
    \label{eq:model_sigma0}
\end{align}
where the coefficients $a_1$ and $a_2$ are determined separately for each type of sequence, each branch, and each azimuthal index $m$. This functional form captures the nearly universal behaviour of the $f$-mode across all EoSs very well.

\begin{figure}[htbp]
    \centering
    \includegraphics[width=1\linewidth]{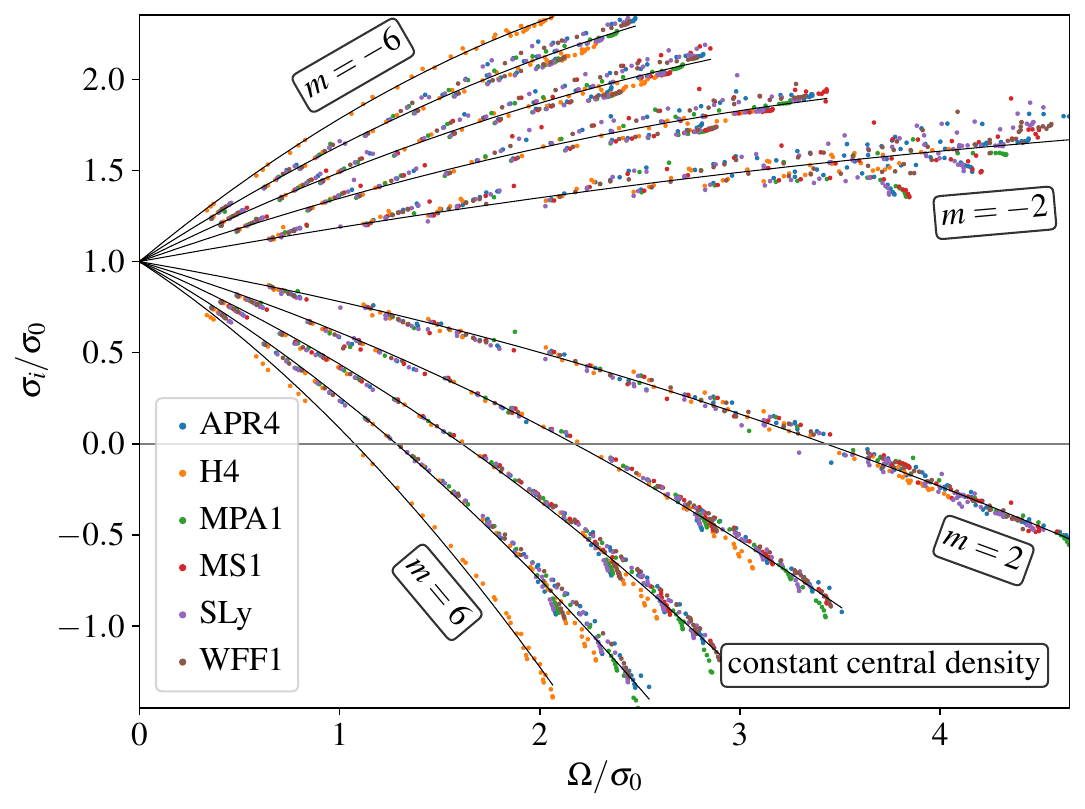}
    \caption{Universal relations for $f$-mode frequencies with $l=|m|$ for sequences of constant central energy density as observed in the inertial frame; data are shown for $|m| = 2, 3, 4, 5, 6$, comprising a total of 2850 frequency points. The potentially unstable $f$-mode branch ($m>0$) displays a very universal behavior which a quadratic fit captures very well; the largest deviations occur close to the mass-shedding limit. The fit coefficients can be found in Tabs.~\ref{tab:fit_eps_c_sigma0_inert_u} and \ref{tab:fit_eps_c_sigma0_inert_s}.}
    \label{fig:sigma-Omega-inert}
\end{figure}

Figure~\ref{fig:sigma-Omega-inert} illustrates these results for $|m| = 2, 3, 4, 5, 6$ for sequences of constant central energy density. In total, the dataset contains 1443 frequencies for the unstable branch and 1407 for the stable branch. Even though the plot contains data points for ten different values for $m$, the individual branches remain clearly separated. The potentially unstable branches ($m>0$) exhibit very small scatter and are well described by a quadratic fit. The corresponding coefficients are listed in Tab.~\ref{tab:fit_eps_c_sigma0_inert_u}; the root mean square error (RMSE) remains below about $4.2\%$ of the corresponding non-rotating frequency $\sigma_0$ for all $m$. The last column lists the value of $\Omega/\sigma_0$ at which the fit crosses zero, i.e.\ the rotation rate where the $f$-mode may become CFS-unstable. The stable branches ($m<0$) show a slightly larger deviation for $|m| \le 4$; they can be well described by the same quadratic fit, too; we show the corresponding coefficients in Tab.~\ref{tab:fit_eps_c_sigma0_inert_s}. The RMSE remains below about $7.3\%$. The errors for $|m|=6$ are not comparable with those for lower $|m|$, since they contain no EoS-dependent spread.

\begin{table}[htbp]
    \centering
    \caption{Coefficients for the fitting function provided in Eq.~\eqref{eq:model_sigma0} for the potentially unstable branch of the $f$-mode in the inertial frame for sequences of constant central density. RMSE denotes the root mean square error, expressed as a percentage relative to the non-rotating frequency $\sigma_0$. The value $\Omega_\mathrm{n}/\sigma_0$ denotes the normalised angular rotation rate, at which the $f$-mode becomes CFS-unstable, i.e. $\sigma_\mathrm{i} (\Omega_\mathrm{n}/\sigma_0) = 0$.}
    \label{tab:fit_eps_c_sigma0_inert_u}
    \sisetup{
        table-number-alignment=center,
        separate-uncertainty = true,
        detect-all
    }
    \begin{tabular}{c
        |
        S[table-format=+1.3,round-mode=figures,round-precision=3]
        S[table-format=+1.4,round-mode=figures,round-precision=3]
        |
        S[table-format=1.1,round-mode=figures,round-precision=2]
        |
        S[table-format=+1.4,round-mode=figures,round-precision=3]
    }
    \toprule
    {$m$} & {$a_1^\textrm{u}$} & {$a_2^\textrm{u}$} & {RMSE} & {$\Omega_\mathrm{n}/\sigma_0$} \\
    \midrule
    2 &   -0.1900437 &  -0.0296753 &   2.6679015 &  3.4275 \\
    3 &   -0.3286065 &  -0.0608266 &   2.9653107 &  2.1708 \\
    4 &   -0.4679284 &  -0.0952880 &   3.7499188 &  1.6095 \\
    5 &   -0.6133233 &  -0.1297210 &   4.2081076 &  1.2825 \\
    {(\num{6})} &    {(\num{-0.7170623})} &  {(\num{-0.1981872})} &  {(\num{3.5094426})} &  {(\num{1.0751})} \\
    \bottomrule
    \end{tabular}
\end{table}

\begin{table}[htbp]
    \centering
    \caption{Coefficients for the fitting function provided in Eq.~\eqref{eq:model_sigma0} for the stable branch of the $f$-mode in the inertial frame for sequences of constant central density.}
    \label{tab:fit_eps_c_sigma0_inert_s}
    \sisetup{
        table-number-alignment=center,
        separate-uncertainty = true,
        detect-all
    }
    \begin{tabular}{
        S[table-format=+1]
        |
        S[table-format=+1.3,round-mode=figures,round-precision=3]
        S[table-format=+1.4,round-mode=figures,round-precision=3]
        |
        S[table-format=1.1,round-mode=figures,round-precision=2]
    }
    \toprule
    {$m$} & {$a_1^\textrm{s}$} & {$a_2^\textrm{s}$} & {RMSE} \\
    \midrule
    -2 &    0.1989899 &  -0.0118493 &  7.3444 \\
    -3 &    0.3826880 &  -0.0354995 &  4.3972 \\
    -4 &    0.5422678 &  -0.0536629 &  3.7678 \\
    -5 &    0.7124573 &  -0.0769633 &  3.2290 \\
    {(\num{-6})} &    {(\num{0.9103780})} &  {(\num{-0.1258836})} &  {(\num{1.2280})}  \\
    \bottomrule
    \end{tabular}
\end{table}

As expected from earlier work \cite{1998ApJ...492..301S, 1999ApJ...510..854M}, the neutral point $\Omega_\mathrm{n}/\sigma_0$ (where $\sigma_\mathrm{i}=0$) decreases significantly with increasing azimuthal index $m$. This trend follows directly from the stronger rotational splitting of higher-$m$ modes.

With the inclusion of new data points, the fitting coefficients differ slightly from those reported in Ref.~\cite{2020PhRvL.125k1106K}, but the deviations remain very small. On the stable branch, the predicted frequencies differ by less than 1.5\% across the entire fitted range. On the potentially unstable branch, the absolute difference in $\sigma_\mathrm{i}/\sigma_0$ remains below 0.008. We avoid quoting a relative deviation here, since the zero crossing would otherwise produce an infinite or misleading value.

For sequences of constant gravitational mass or constant baryon mass, the data show the same qualitative behaviour, albeit with a somewhat larger scatter in most cases. We do not show plots, but provide only the fit coefficients, RMSE values, and (for the potentially unstable branch) the neutral values of $\Omega/\sigma_0$ in \cref{tab:fit_M_sigma0_inert_u,tab:fit_M_sigma0_inert_s,tab:fit_Mo_sigma0_inert_u,tab:fit_Mo_sigma0_inert_s} in App.~\ref{app:fit-sigma0}. Note that for a fixed azimuthal index $m$, the neutral points are similar across the three sequence types but not identical. This is expected, since neutron star models with $\sigma_\mathrm{i}=0$ correspond to different nonrotating configurations depending on whether the central density, gravitational mass, or baryon mass is held fixed, and thus have different reference frequencies $\sigma_0$.

\subsection{Frequencies as a function of \texorpdfstring{$\Omega/\Omega_K$}{Omega/OmegaK} in the comoving frame}
\label{ssec:OmegaK}

We now examine the $f$-mode frequency as a function of the normalized rotation rate $\Omega/\Omega_K$, i.e., the star’s rotation rate relative to the Kepler limit. We find that the tightest universal behaviour emerges when the frequency is measured in the comoving frame. The comoving-frame frequency $\sigma_\mathrm{c}$ is related to its inertial-frame counterpart $\sigma_\mathrm{i}$ via
\begin{equation}
    \sigma_\mathrm{c}
        = \sigma_\mathrm{i}
        + \frac{m\Omega}{2\pi}.
\end{equation}
In contrast to the parametrization in terms of $\Omega/\sigma_0$ discussed in Sec.~\ref{ssec:sigma0}, where the potentially unstable branch ($m>0$) showed the tighter relation, the parametrization with respect to $\Omega/\Omega_K$ yields a cleaner universal behaviour for the stable branch. The universality remains tight up to $\Omega/\Omega_K \approx 0.9$ but begins to deteriorate for rotation rates approaching the Kepler limit.

\begin{figure}[htbp]
    \centering
    \includegraphics[width=1.0\linewidth]{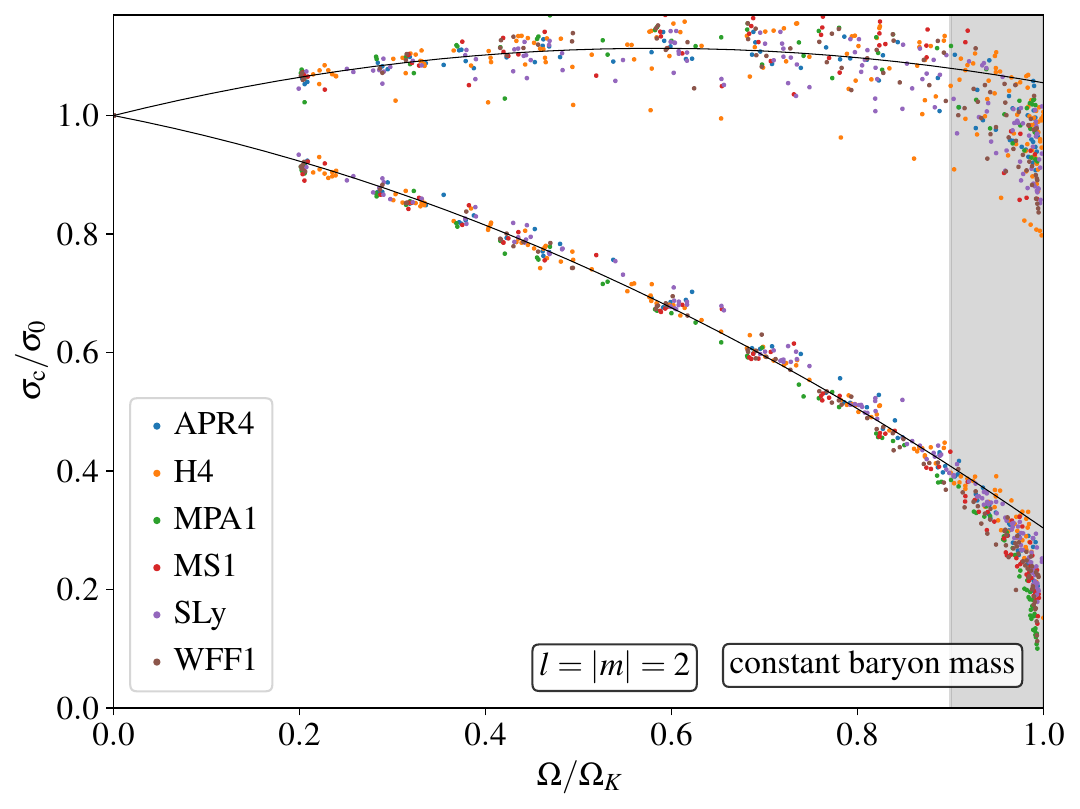}
    \caption{Frequency of the $f$-mode as a function of $\Omega/\Omega_K$ measured in the comoving frame for sequences of constant baryon mass. Only data for $l=|m|=2$ are shown because the scatter clouds for different $m$ overlap substantially in this parametrization. The solid black curves depict the quadratic fits of Eq.~\eqref{eq:model_OmegaK}. The stable (lower) branch follows the universal relation closely up to $\Omega/\Omega_K = 0.9$. Very near the Kepler limit ($\Omega/\Omega_K > 0.9$, depicted by the grey shaded area), the frequency deviates strongly from quadratic behaviour; these points are neither captured by nor included in the fit. The fit coefficients can be found in Tabs.~\ref{tab:fit_Mo_OmegaK_comov_u} and \ref{tab:fit_Mo_OmegaK_comov_s}.}
    \label{fig:Mo_OmegaK_comov_lm2}
\end{figure}

For the present analysis, we employ the same functional form as in the prior study~\cite{2020PhRvL.125k1106K},
\begin{equation}
    \frac{\sigma_\mathrm{c}}{\sigma_0}
        = 1
        + b_1 \left( \frac{\Omega}{\Omega_K} \right)
        + b_2 \left( \frac{\Omega}{\Omega_K} \right)^2 ,
    \label{eq:model_OmegaK}
\end{equation}
where the coefficients $b_1$ and $b_2$ are determined separately for the potentially unstable branch ($m>0$) and the stable branch ($m<0$). While Fig.~\ref{fig:Mo_OmegaK_comov_lm2} displays all data points up to the Kepler limit (note that in the comoving frame the stable branch lies at lower frequency than the potentially unstable branch), the fits are performed solely in the range
\begin{equation}
    0 \le \Omega/\Omega_K \le 0.9.
\end{equation}
Data points closer to the Kepler limit are excluded because the EoS-dependent spread increases significantly near mass shedding, and the sharp deviations in this region are not well captured by a quadratic model. Within the fitted range, the quadratic model reproduces the data extremely well.

Figure~\ref{fig:Mo_OmegaK_comov_lm2} demonstrates that the quadratic model captures the approximately universal behaviour of both branches within the fitted regime. Deviations increase toward the Kepler limit but remain small for $\Omega/\Omega_K \le 0.9$.  Because the fit is restricted to this range, the coefficients provided for $m=2$ and $m=-2$ in \cref{tab:fit_Mo_OmegaK_comov_u,tab:fit_Mo_OmegaK_comov_s}, respectively, differ considerably from those reported in Ref.~\cite{2020PhRvL.125k1106K}. Nevertheless, the fits themselves remain very similar for rotation rates up to 80\% of the Kepler limit: deviations on the stable branch are below 1\,\%, while those on the unstable branch remain under 2\,\%.  Closer to the Kepler limit, the new fits predict slightly lower frequencies and show larger deviations from the previous fits, as expected given that this region was excluded from the fit.

\begin{table}[htbp]
    \centering
    \caption{Fit coefficients for the potentially unstable branch of the $f$-mode for sequences of constant baryon mass, based on the comoving-frame frequency and the fitting function in Eq.~\eqref{eq:model_OmegaK}. Only data with $\Omega/\Omega_K \le 0.9$ have been used for the fit and the RMSE calculation.}
    \label{tab:fit_Mo_OmegaK_comov_u}
    \sisetup{
        table-number-alignment = center,
        separate-uncertainty  = true,
        detect-all
    }
    \begin{tabular}{
        S[table-format=1]
        |
        S[table-format=+1.4,round-mode=figures,round-precision=3]
        S[table-format=+1.4,round-mode=figures,round-precision=3]
        S[table-format=2.1,round-mode=figures,round-precision=2]
    }
    \toprule
    {$m$} & {$b_1^\mathrm{u}$} & {$b_2^\mathrm{u}$} & {RMSE} \\
    \midrule
    2 &    0.3895759 &  -0.3343459 &   3.0446253 \\
    3 &    0.3393718 &  -0.4138426 &   2.2193229 \\
    4 &    0.2884849 &  -0.4134785 &   2.2394735 \\
    5 &    0.2595525 &  -0.4274267 &   2.0379596 \\
    {(\num{6})} &    {(\num{0.2318970})} &  {(\num{-0.4553137})} &  {(\num{3.1511244})}  \\
    \bottomrule
    \end{tabular}
\end{table}

The fitting coefficients for the stable branch are listed in Table~\ref{tab:fit_Mo_OmegaK_comov_s}. For sequences of constant central density and constant gravitational mass, we observe the same qualitative behaviour. The corresponding coefficients for these additional sequence types are collected in \cref{tab:fit_eps_c_OmegaK_comov_u,tab:fit_eps_c_OmegaK_comov_s,tab:fit_M_OmegaK_comov_u,tab:fit_M_OmegaK_comov_s} in App.~\ref{app:fit-OmegaK}. In this parametrization (with respect to $\Omega/\Omega_K$), sequences of constant central density tend to exhibit slightly larger scatter than sequences of constant gravitational or baryon mass.

\begin{table}[htbp]
    \centering
    \caption{Same as Table~\ref{tab:fit_Mo_OmegaK_comov_u}, but for the stable branch.}
    \label{tab:fit_Mo_OmegaK_comov_s}
    \sisetup{
        table-number-alignment = center,
        separate-uncertainty  = true,
        detect-all
    }
    \begin{tabular}{
        S[table-format=+1]
        |
        S[table-format=+1.4,round-mode=figures,round-precision=3]
        S[table-format=+1.4,round-mode=figures,round-precision=3]
        S[table-format=2.1,round-mode=figures,round-precision=2]
    }
    \toprule
    {$m$} & {$b_1^\mathrm{s}$} & {$b_2^\mathrm{s}$} & {RMSE} \\
    \midrule
    -2 &   -0.3072005 &  -0.3893395 &  1.5006 \\
    -3 &   -0.2151658 &  -0.3889613 &  1.0076 \\
    -4 &   -0.1683985 &  -0.4016032 &  1.0335 \\
    -5 &   -0.1413338 &  -0.4073025 &  1.0354 \\
    {(\num{-6})} &    {(\num{-0.1236807})} &  {(\num{-0.4163807})} &  {(\num{1.6601})}  \\
    \bottomrule
    \end{tabular}
\end{table}

\subsection{Frequencies as a function of \texorpdfstring{$T/|W|$}{T/|W|}}

The star's rotation rate can also be encoded via the ratio $T/|W|$, which is the ratio of the kinetic energy $T$ to the gravitational binding energy $W$. This ratio is commonly used to quantify the rotation of differentially rotating stars \cite{1986ApJS...61..479H, 1986ApJ...304..115F, 1998ApJ...492..301S, 2002ApJ...568L..41Y, 2010PhRvD..81h4019K, 2010CQGra..27k4104C} since their rotation rate $\Omega$ is not well-defined. Even though we deal only with uniformly rotating stars in this study, we also use the ratio $T/|W|$ to establish universal relations for the $f$-mode frequency.

We know from earlier, cf.~Sec.~\ref{ssec:sigma0}, that the $f$-mode frequency $\sigma$ experiences, to lowest order, a correction that is linear in the rotation rate $\Omega$. As we have $T = \frac{1}{2} I \Omega^2$, we subsequently need to account for terms proportional to $\sqrt{T}$ when fitting the $f$-mode frequency as a function of $T/|W|$. Hence, we propose the fitting function
\begin{align}
    \frac{\sigma_\text{i,c}}{\sigma_0}
        = 1 + g_1 \sqrt{\frac{T}{|W|}} + g_2 \left( \sqrt{\frac{T}{|W|}} \right)^2,
    \label{eq:model_TW}
\end{align}
where we again rely on sequences of neutron stars and normalise the $f$-mode frequency $\sigma$ with the $f$-mode frequency $\sigma_0$ of the non-rotating model. We employ this functional dependence for the $f$-mode frequency in both the inertial and comoving frame.

\subsubsection{Inertial frame}
\label{ssec:TW_inert}

\begin{figure}
    \centering
    \includegraphics[width=1\linewidth]{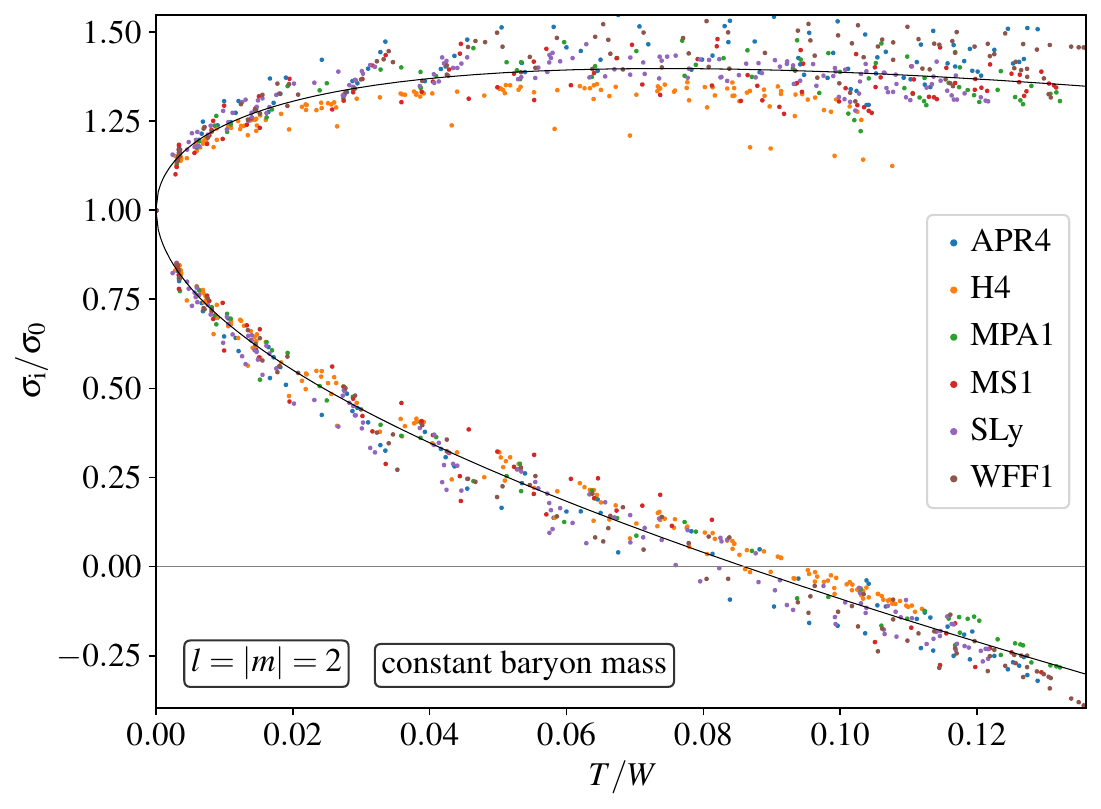}
    \caption{Quadrupolar $f$-mode frequency in the inertial frame as function of $T/|W|$ for sequences of constant baryon mass. $\sigma_0$ is the $f$-mode frequency of the non-rotating member of the sequence. The black lines depict the fits according to Eq.~\eqref{eq:model_TW}. The potentially unstable branch becomes CFS-unstable at $T/|W| \approx 0.086$, consistent with previous studies~\cite{1998ApJ...492..301S, 1999ApJ...510..854M, 2020PhRvD.102f4026K}. The fit coefficients are listed in Tabs.~\ref{tab:fit_Mo_TW_inert_u} and \ref{tab:fit_Mo_TW_inert_s}.}
    \label{fig:Mo_TW_inert_lm2}
\end{figure}

Figure~\ref{fig:Mo_TW_inert_lm2} shows our results for both branches of the quadrupolar $f$-mode, including the quadratic fits described by Eq.~\eqref{eq:model_TW}. Compared to the asteroseismological relation in Fig.~\ref{fig:sigma-Omega-inert}, the frequency data exhibit a visibly larger scatter. This behaviour is expected: the relation between $T/|W|$ and the rotation rate $\Omega$ is known to display a broader intrinsic spread~\cite{2026MNRAS.551g1522K}, and this inevitably carries over to any frequency relation expressed in terms of $T/|W|$.

In this parametrisation, the scatter clouds corresponding to different values of $m$ lie relatively close to each other and overlap substantially. As a result, the individual clouds would not be visually separable in a single plot. To present the relation clearly, we therefore restrict Fig.~\ref{fig:Mo_TW_inert_lm2} to the representative case $|m|=2$. We show the fit coefficients in Tabs.~\ref{tab:fit_Mo_TW_inert_u} and \ref{tab:fit_Mo_TW_inert_s}. For reference, the complete set of data for all values of $m$, together with their respective fits, is shown in Fig.~\ref{fig:Mo_TW_inert} in App.~\ref{app:fit-TW_inert}.

As we have shown the coefficients for constant-baryon-mass sequences here, we show the coefficients for the fits for constant-density and constant-gravitational-mass sequences in \cref{tab:fit_eps_c_TW_inert_u,tab:fit_eps_c_TW_inert_s,tab:fit_M_TW_inert_u,tab:fit_M_TW_inert_s} in App.~\ref{app:fit-TW_inert}.

\begin{table}[htbp]
    \centering
    \caption{Coefficients $g_i$ to be used in  Eq.~\eqref{eq:model_TW} for the potentially unstable branch of the $f$-mode frequency as observed in the inertial frame (cf.~Fig.~\ref{fig:Mo_TW_inert_lm2}) for constant-baryon-mass sequences. The last column shows $(T/|W|)_0$ which is the value of $T/|W|$ at which the fit changes sign; as the data show some spread, this is the approximate value of $T/|W|$ beyond which the $f$-mode may become CFS-unstable.}
    \label{tab:fit_Mo_TW_inert_u}
    \sisetup{
        table-number-alignment=center,
        separate-uncertainty = true,
        detect-all
    }
    \begin{tabular}{
        c
        |
        S[table-format=+1.2,round-mode=figures,round-precision=3]
        S[table-format=+1.3,round-mode=figures,round-precision=3]
        |
        S[table-format=1.1,round-mode=figures,round-precision=2]
        |
        S[table-format=+1.3,round-mode=figures,round-precision=2]
    }
    \toprule
    {$m$} & {$g_1^\textrm{u}$} & {$g_2^\textrm{u}$} & {RMSE} & {$(T/|W|)_0$} \\
    \midrule
    2 &   -2.9458114 &  -1.5877274 &   4.2414799 &  0.0859 \\
    3 &   -3.8497062 &  -1.1549415 &   4.1935882 &  0.0586 \\
    4 &   -4.5551262 &  -1.0466911 &   4.4160276 &  0.0439 \\
    5 &   -5.2689157 &  -0.7131840 &   3.3662373 &  0.0343 \\
    {(\num{6})} &    {(\num{-6.0558975})} &  {(\num{0.4841748})} &  {(\num{3.5821388})}  &  {(\num{0.0280})}\\
    \bottomrule
    \end{tabular}
\end{table}

\begin{table}[htbp]
    \centering
    \caption{Coefficients for Eq.~\eqref{eq:model_TW} for the stable branch as measured in the inertial frame (cf.~Fig.~\ref{fig:Mo_TW_inert_lm2}) for constant-baryon-mass sequences.}
    \label{tab:fit_Mo_TW_inert_s}
    \sisetup{
        table-number-alignment=center,
        separate-uncertainty = true,
        detect-all
    }
    \begin{tabular}{
        c
        |
        S[table-format=+1.2,round-mode=figures,round-precision=3]
        S[table-format=+1.2,round-mode=figures,round-precision=3]
        |
        S[table-format=1.1,round-mode=figures,round-precision=2]
    }
    \toprule
    {$m$} & {$g_1^\textrm{s}$} & {$g_2^\textrm{s}$} & {RMSE} \\
    \midrule
    -2 &    2.9194590 &  -5.3595714 &  5.6767 \\
    -3 &    3.8002569 &  -5.7665127 &  6.0011 \\
    -4 &    4.6237231 &  -6.5209056 &  6.1665 \\
    -5 &    5.3318445 &  -7.2554267 &  6.7488 \\
    {(\num{-6})} &    {(\num{6.1093513})} &  {(\num{-9.9900436})} &  {(\num{8.1921})} \\
    \bottomrule
    \end{tabular}
\end{table}

\subsubsection{Comoving frame}
\label{ssec:TW_comov}

Similar to what we observed earlier when expressing the $f$-mode frequency in terms of the star's normalised angular rotation rate, we find that the stable branch follows a tighter fit when expressed in the comoving frame. We still use the same quadratic expansion given in Eq.~\eqref{eq:model_TW}. However, the potentially unstable branch shows comparably larger variation, so we neither show results for this case nor do we attempt to fit the data.

\begin{figure}
    \centering
    \includegraphics[width=1\linewidth]{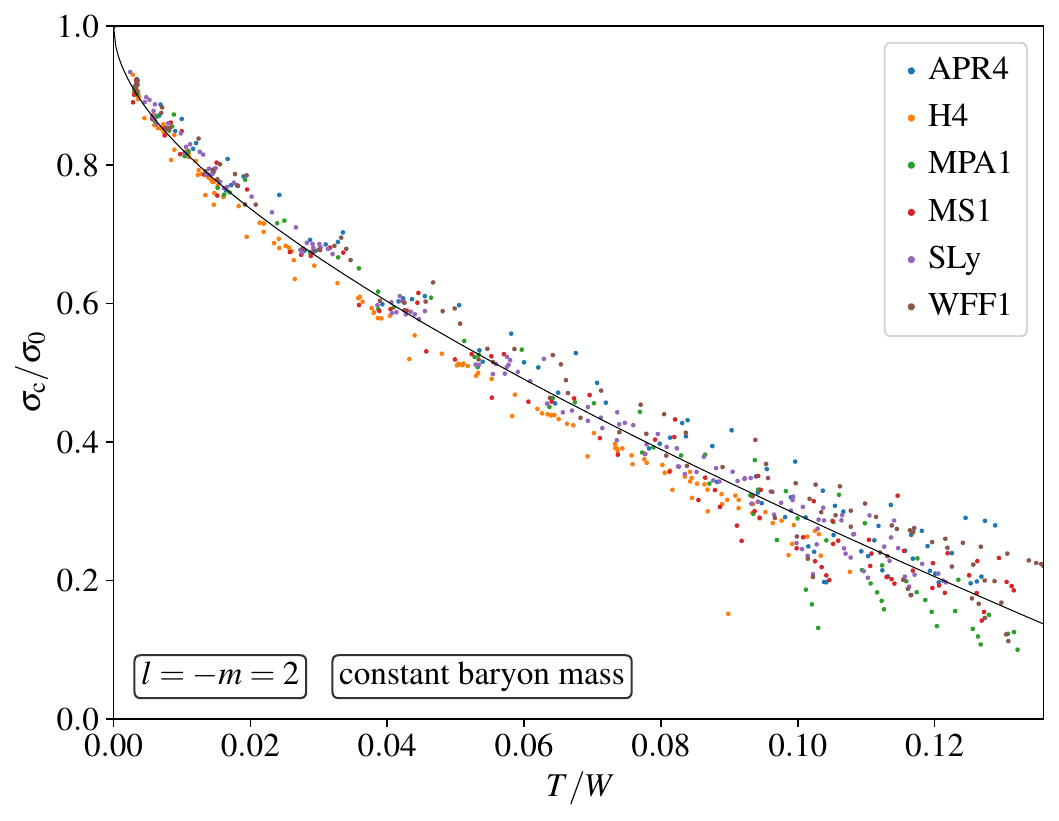}
    \caption{Frequency of the stable branch ($m=-2$) in the comoving frame as function of $T/|W|$ for sequences of constant baryon mass. $\sigma_0$ is the $f$-mode frequency of the non-rotating member of the sequence. The black line depicts the fit according to Eq.~\eqref{eq:model_TW}. The fit coefficients are listed in Tab.~\ref{tab:fit_Mo_TW_comov_s}.}
    \label{fig:Mo_TW_comov_lm2}
\end{figure}

We show the frequencies of the stable branch for constant-baryon-mass sequences in Fig.~\ref{fig:Mo_TW_comov_lm2} for $m=-2$ only, as the scatter clouds for different values of $m$ would substantially overlap. We do show the fit coefficients in \cref{tab:fit_Mo_TW_comov_s} along with the RMSE. We show the coefficients for sequences of constant density and gravitational mass in \cref{tab:fit_eps_c_TW_comov_s,tab:fit_M_TW_comov_s}, respectively, in App.~\ref{app:fit-TW_comov}.

\begin{table}[htbp]
    \centering
    \caption{Coefficients for Eq.~\eqref{eq:model_TW} for the stable branch as measured in the comoving frame (cf.~Fig.~\ref{fig:Mo_TW_comov_lm2}) for constant-baryon-mass sequences.}
    \label{tab:fit_Mo_TW_comov_s}
    \sisetup{
        table-number-alignment=center,
        separate-uncertainty = true,
        detect-all
    }
    \begin{tabular}{
        c
        |
        S[table-format=+1.3,round-mode=figures,round-precision=3]
        S[table-format=+1.2,round-mode=figures,round-precision=3]
        |
        S[table-format=1.1,round-mode=figures,round-precision=2]
    }
    \toprule
    {$m$} & {$g_1^\textrm{s}$} & {$g_2^\textrm{s}$} & {RMSE} \\
    \midrule
    -2 &   -1.5646692 &  -2.1017266 &  3.1986 \\
    -3 &   -1.2293725 &  -2.1183539 &  2.1792 \\
    -4 &   -1.0343874 &  -2.3590179 &  2.2036 \\
    -5 &   -0.9081282 &  -2.5980238 &  2.3651 \\
    {($-6$)} &   {(\num{-0.8904835})} &  {(\num{-3.1073982})} & {(\num{2.7346})} \\
    \bottomrule
    \end{tabular}
    
\end{table}

\subsection{Sequence-free fit involving the effective compactness \texorpdfstring{$\eta$}{eta}}

Another fitting relation which can easily be implemented in solving the inverse problem is incorporating the \emph{effective compactness} $\eta := \sqrt{\bar{M}^3/I_{45}}$ (which is closely related to the compactness $M/R$), where $\bar{M}:=M/M_\odot$ and $I_{45}:=I/10^{45}\unit{g}\,\unit{cm}^2$ are the star's scaled gravitational mass and moment of inertia, inspired by \cite{2010ApJ...714.1234L}. We will be guided by the model employed in the Cowling approximation which reproduces the $f$-mode frequency of a particular neutron star from its rotation rate, gravitational mass, and effective compactness \cite{2015PhRvD..92l4004D}. We propose the fitting formula
\begin{align}
    \hat{\sigma}_\text{i}
    & =
    \left(
        c_1 + c_2 {\hat \Omega} + c_3 {\hat \Omega}^2
    \right)
    \nonumber\\
    & \hphantom{=} +
    \left(
        d_1 + d_2 {\hat \Omega} + d_3 {\hat \Omega}^2
    \right) \eta
    \nonumber\\
    & \hphantom{=} +
    \left(
        e_1 + e_2 {\hat \Omega} + e_3 {\hat \Omega}^2
    \right) \eta^2,
    \label{eq:fit-freq-alter}
\end{align}
where $\hat{\sigma}_\text{i} := \bar{M}\sigma_\text{i}/\unit{kHz}$ and $\hat{\Omega} := \bar{M}\Omega/\unit{kHz}$.

Compared to our previous study, which used only a linear dependence on $\eta$, we now include quadratic terms in $\eta$. The earlier model already performed well, but the addition of $\eta^2$ noticeably improves the description of the data. For illustration, consider the frequency estimate reported by Chaurasia \etal~\cite{2018PhRvD..98j4005C}; they arrived at an estimate of $\sim 2.09\,$kHz for their $f$-mode frequency. Our earlier fit predicted a value of $2.156\,$kHz \cite{2020PhRvD.102f4026K}, whereas the present model yields $2.137\,$kHz, reducing the deviation from about $66\,\unit{Hz}$ to $47\,\unit{Hz}$.

Equation~\eqref{eq:fit-freq-alter} contains nine coefficients ($c_i$, $d_i$, $e_i$) to be determined from the data. To enforce consistency between the co- and counter-rotating branches, we first fit only the non-rotating configurations, i.e.\ we set $\hat{\Omega}=0$ and determine only the parameters $c_1$, $d_1$, $e_1$. These values are then held fixed while fitting the full rotating sequences. The resulting coefficients are listed in \cref{tab:fit_u_eta,tab:fit_s_eta}.

\begin{figure}
    \centering
    \includegraphics[width=1\linewidth]{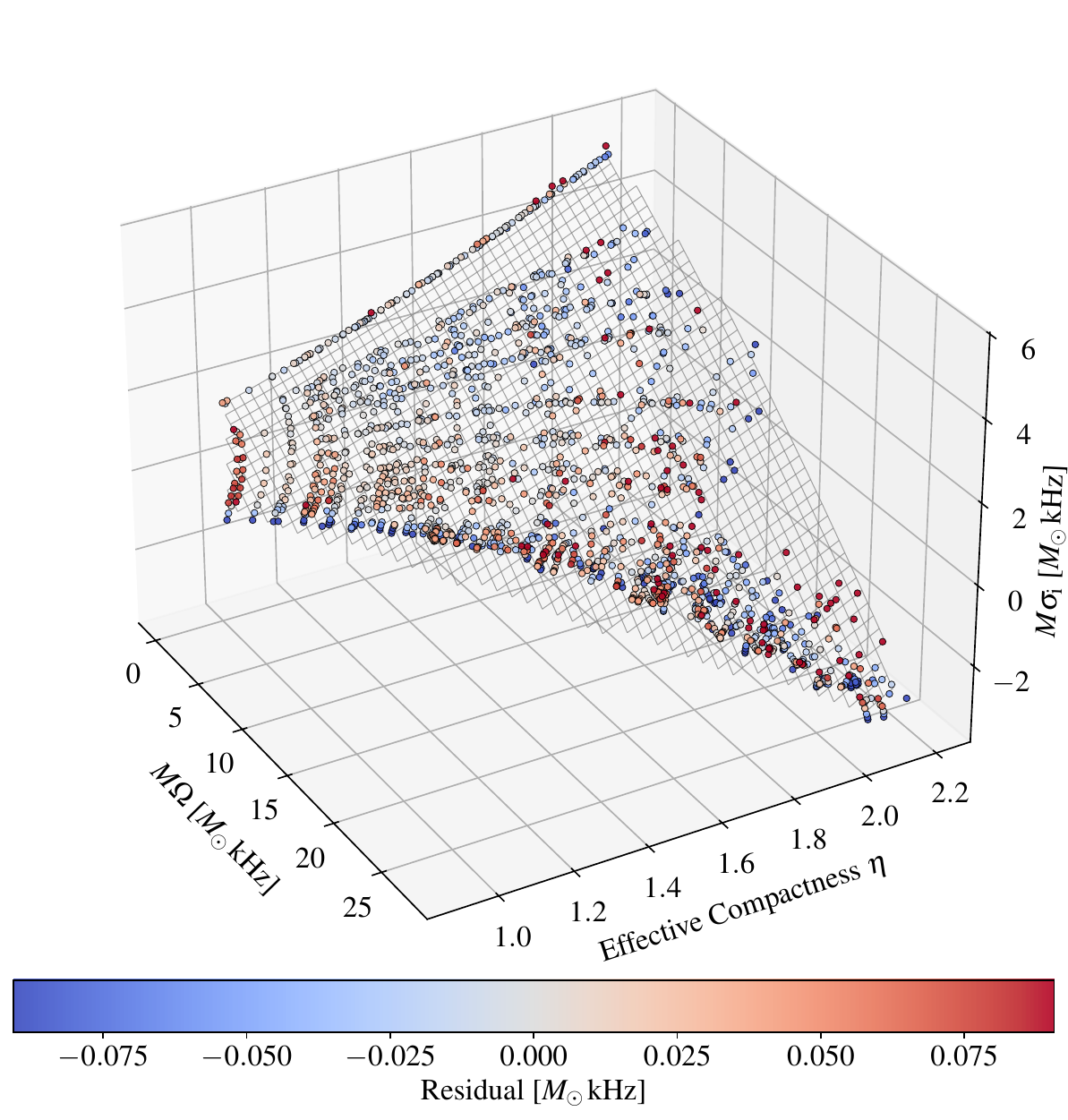}
    \caption{Potentially unstable branch with 1625 data points for $m=2$ in the $(\hat{\Omega},\eta,\hat{\sigma}_\mathrm{i})$ space. The mesh shows the fit corresponding to Eq.~\eqref{eq:fit-freq-alter}. Points are colour-coded by their deviation from the fit.}
    \label{fig:fmode-eta-l2m2}
\end{figure}

A visualisation of the fit quality is provided in Fig.~\ref{fig:fmode-eta-l2m2}, where the 1625 computed frequencies of the potentially unstable branch are shown together with the fitted surface. The data points are colour-coded according to their deviation from the fit. Note that the plotted deviation corresponds to $\Delta\hat{\sigma}_\mathrm{i}=\bar{M}\Delta\sigma_\mathrm{i}$; since the stellar masses span the range $[1.13, 3.30]\,M_\odot$, the actual frequency error is typically smaller by a factor of about $1$–$3$.

\begin{table*}[htbp]
    \centering
    \caption{Fitted coefficients $c_i^\mathrm{u}$, $d_i^\mathrm{u}$, and $e_i^\mathrm{u}$ for the potentially unstable ($m>0$) branch, corresponding to the model given in Eq.~\eqref{eq:fit-freq-alter}. For each azimuthal index $m$, the root-mean-square error (RMSE) refers to the residuals of $\hat{\sigma}_\mathrm{i} = \bar{M}\sigma_\mathrm{i}$. The non-rotating coefficients $c_1$, $d_1$, and $e_1$ are fixed from the $\hat{\Omega}=0$ fit as described in the main text.}
    \label{tab:fit_u_eta}
    \sisetup{
        table-number-alignment=center,
        separate-uncertainty = true,
        detect-all
    }
    \begin{tabular}{
        c
        |
        S[table-format=+1.3,round-mode=figures,round-precision=3]
        S[table-format=+1.3,round-mode=figures,round-precision=3]
        S[table-format=+1.5,round-mode=figures,round-precision=3]
        S[table-format=+1.3,round-mode=figures,round-precision=3]
        S[table-format=+1.3,round-mode=figures,round-precision=3]
        S[table-format=+1.5,round-mode=figures,round-precision=3]
        S[table-format=+1.3,round-mode=figures,round-precision=3]
        S[table-format=+1.4,round-mode=figures,round-precision=3]
        S[table-format=+1.6,round-mode=figures,round-precision=3]
        |
        S[table-format=1.4,round-mode=figures,round-precision=3]
    }
    \toprule
    {$m$} & {$c_1^\textrm{u}$} & {$c_2^\textrm{u}$} & {$c_3^\textrm{u}$} 
          & {$d_1^\textrm{u}$} & {$d_2^\textrm{u}$} & {$d_3^\textrm{u}$} 
          & {$e_1^\textrm{u}$} & {$e_2^\textrm{u}$} & {$e_3^\textrm{u}$}
          & {RMSE} \\
    \midrule
2 & -0.18565650 & -0.26941069 & -0.00888640 &  0.86450691 &  0.12453369 &  0.00192312 &  0.81539251 & -0.05211920 &  0.00055426 &  0.06351054  \\
3 & -0.32025973 & -0.47317115 & -0.01903111 &  1.40395531 &  0.15944656 &  0.01004875 &  0.95305102 & -0.05113464 & -0.00168122 &  0.19682844  \\
4 & -0.43299003 & -0.56593885 & -0.04522617 &  1.77914584 &  0.09008961 &  0.03442216 &  1.09294984 & -0.02727894 & -0.00788826 &  0.20004580  \\
5 & -0.90854830 & -0.88248928 & -0.05996116 &  2.42031094 &  0.34485356 &  0.04217653 &  1.15709679 & -0.11606171 & -0.00833207 &  0.24433839  \\
{($6$)} & {(\num{-0.334})} & {(\num{-1.11})} & {(\num{-0.0687})} & {(\num{1.78})} & {(\num{0.443})} & {(\num{0.0458})} & {(\num{1.53})} & {(\num{-0.137})} & {(\num{-0.00931})} & {(\num{0.167})} \\
    \bottomrule
    \end{tabular}
\end{table*}

\begin{table*}[htbp]
    \centering
    \caption{Same as \cref{tab:fit_u_eta}, but for the stable branch ($m<0$).}
    \label{tab:fit_s_eta}
    \sisetup{
        table-number-alignment=center,
        separate-uncertainty = true,
        detect-all
    }
    \begin{tabular}{
        S[table-format=+1]
        |
        S[table-format=+1.3,round-mode=figures,round-precision=3]
        S[table-format=+1.5,round-mode=figures,round-precision=3]
        S[table-format=+1.6,round-mode=figures,round-precision=3]
        S[table-format=+1.3,round-mode=figures,round-precision=3]
        S[table-format=+1.4,round-mode=figures,round-precision=3]
        S[table-format=+1.5,round-mode=figures,round-precision=3]
        S[table-format=+1.3,round-mode=figures,round-precision=3]
        S[table-format=+1.5,round-mode=figures,round-precision=3]
        S[table-format=+1.6,round-mode=figures,round-precision=3]
        |
        S[table-format=1.4,round-mode=figures,round-precision=3]
    }
    \toprule
    {$m$} & {$c_1^\textrm{s}$} & {$c_2^\textrm{s}$} & {$c_3^\textrm{s}$} 
          & {$d_1^\textrm{s}$} & {$d_2^\textrm{s}$} & {$d_3^\textrm{s}$} 
          & {$e_1^\textrm{s}$} & {$e_2^\textrm{s}$} & {$e_3^\textrm{s}$}
          & {RMSE} \\
    \midrule
-2 & -0.18565650 &  0.00406335 & -0.00004142 &  0.86450691 &  0.24059751 & -0.00972375 &  0.81539251 & -0.06241172 &  0.00438396 &  0.12724476  \\
-3 & -0.32025973 &  0.37323584 & -0.01392762 &  1.40395531 & -0.05409619 &  0.00960516 &  0.95305102 &  0.03530696 & -0.00226397 &  0.10909008  \\
-4 & -0.43299003 &  0.51138357 & -0.02198830 &  1.77914584 &  0.00185760 &  0.01484627 &  1.09294984 &  0.00976925 & -0.00295130 &  0.13614278  \\
-5 & -0.90854830 &  0.46215851 &  0.00229863 &  2.42031094 &  0.24954453 & -0.01504076 &  1.15709679 & -0.06102603 &  0.00564308 &  0.16643644  \\
{($-6$)} & {(\num{-0.334})} & {(\num{0.691})} & {(\num{-0.0241})} & {(\num{1.78})} & {(\num{0.183})} & {(\num{0.0122})} & {(\num{1.53})} & {(\num{-0.0405})} & {(\num{-0.00222})} & {(\num{0.0271})} \\    \bottomrule
    \end{tabular}
\end{table*}

\section{Discussion and Outlook}
\label{sec:discussion}

In this work we have carried out the most extensive time–domain study to date of the $f$-mode oscillations of rapidly rotating neutron stars in full general relativity. Building upon the numerical framework introduced in Ref.~\cite{2020PhRvD.102f4026K}, we parallelised our evolution code using MPI and achieved near-optimal strong scaling across the number of employed CPU cores. This computational improvement enabled the time evolution of a substantially larger dataset of equilibrium models, where we constructed three types of sequences (constant central energy density, constant gravitational mass, and constant baryon mass). The resulting catalogue of 2114 stellar configurations, evolved for five values of the azimuthal index~$m$ and multiple artificial-viscosity settings, yielded 11442 validated $f$-mode frequencies. This broad survey across six realistic equations of state allowed us to reassess previously proposed universal relations and to generalise them to higher $|m|$ values; the results for $|m|=6$ await confirmation with further EoSs.

We first extended our earlier asteroseismological relations involving two normalisations of the rotation rate, $\Omega/\sigma_0$ and $\Omega/\Omega_K$, to larger $|m|$. For the inertial-frame frequencies, where the potentially unstable branch shows remarkably small scatter, the fits in terms of $\Omega/\sigma_0$ show high accuracy. Conversely, in the comoving frame, the stable branch displays comparatively small EoS spread when expressed in terms of $\Omega/\Omega_K$. Using the relations for the unstable branch, we also provide updated estimates of the rotation rates $\Omega/\sigma_0$ at which the $f$-mode may become CFS-unstable.

In addition, we introduced new relations that encode rotation via the ratio $T/|W|$. These are showing good EoS-independence for the inertial-frame unstable branch and for the comoving-frame stable branch. Based on these results, we give estimates for the critical values of $T/|W|$ at which the $f$-mode becomes CFS-unstable.

Finally, we revisited the sequence-independent relation involving the effective compactness $\eta$. Including a quadratic term $\eta^2$ noticeably improves the fit quality and yields a more accurate prediction when compared with a previously published $f$-mode frequency~\cite{2018PhRvD..98j4005C}. We also extend our list of coefficients to higher $|m|$.

The relations derived here can be readily used in EoS-inference frameworks that incorporate asteroseismological constraints. A natural extension of the present work is to include differentially rotating configurations or finite-temperature equations of state, both of which are relevant for nascent neutron stars and for post-merger remnants in binary neutron-star coalescences.

\begin{acknowledgments}
CK thanks Erich Gaertig for numerous valuable discussions and for his constructive and insightful comments. CK gratefully acknowledges the generous hospitality of Achim St\"o\ss{}l during an extended visit where substantial parts of this project were completed, as well as his valuable comments. This work was funded by the Deutsche Forschungsgemeinschaft (DFG, German Research Foundation) – 413873357.
The author acknowledges support by the High Performance and Cloud Computing Group at the Zentrum f\"ur Datenverarbeitung of the University of T\"ubingen, the state of Baden-W\"urttemberg through bwHPC and the German Research Foundation (DFG) through grant no INST 37/935-1 FUGG and project number 455787709 (bwForCluster BinAC 2).
\end{acknowledgments}

\appendix

\section{Additional fitting functions for inertial-frame frequencies as a function of \texorpdfstring{$\Omega/\sigma_0$}{Omega/sigma0}}
\label{app:fit-sigma0}

In Sec.~\ref{ssec:sigma0}, we discussed the results for sequences of constant central energy density and presented the corresponding fits.

Here, we provide the analogous coefficients for the constant-gravitational-mass sequences (\cref{tab:fit_M_sigma0_inert_u,tab:fit_M_sigma0_inert_s}, for the unstable and stable branches, respectively) and the constant-baryon-mass sequences (\cref{tab:fit_Mo_sigma0_inert_u,tab:fit_Mo_sigma0_inert_s}, likewise for the unstable and stable branches). These tables follow the same structure and employ the same fitting function as those shown in the main text. For the potentially unstable branches, we also quote the value of $\Omega_\mathrm{n}/\sigma_0$ at which the fitting function crosses the neutral line, indicating the onset of a possible CFS instability of the $f$-mode.

\begin{table}[htbp]
    \centering
    \caption{Same as Tab.~\ref{tab:fit_eps_c_sigma0_inert_u} (unstable branch, inertial frame, fit to Eq.~\eqref{eq:model_sigma0}) but for sequences of constant gravitational mass.}
    \label{tab:fit_M_sigma0_inert_u}
    \sisetup{
        table-number-alignment=center,
        separate-uncertainty = true,
        detect-all
    }
    \begin{tabular}{c
        |
        S[table-format=+1.4,round-mode=figures,round-precision=3]
        S[table-format=+1.5,round-mode=figures,round-precision=3]
        |
        S[table-format=1.1,round-mode=figures,round-precision=2]
        |
        S[table-format=+1.4,round-mode=figures,round-precision=3]
    }
    \toprule
    {$m$} & {$a_1^\textrm{u}$} & {$a_2^\textrm{u}$} & {RMSE} & {$\Omega_\mathrm{n}/\sigma_0$} \\
    \midrule
    2 &   -0.1840872 &  -0.0389622 &   5.4019311 &  3.2275 \\
    3 &   -0.3315941 &  -0.0737219 &   4.7177984 &  2.0664 \\
    4 &   -0.4668859 &  -0.1200121 &   5.1801098 &  1.5357 \\
    5 &   -0.6160672 &  -0.1631199 &   5.9121918 &  1.2255 \\
    {($6$)} & {(\num{-0.729})} & {(\num{-0.262})} & {(\num{7.1})} & {(\num{1.01})} \\
    \bottomrule
    \end{tabular}
\end{table}

\begin{table}[htbp]
    \centering
    \caption{Same as Tab.~\ref{tab:fit_eps_c_sigma0_inert_s} (stable branch, inertial frame, fit to Eq.~\eqref{eq:model_sigma0}) but for sequences of constant gravitational mass.}
    \label{tab:fit_M_sigma0_inert_s}
    \sisetup{
        table-number-alignment=center,
        separate-uncertainty = true,
        detect-all
    }
    \begin{tabular}{
        S[table-format=+1]
        |
        S[table-format=+1.4,round-mode=figures,round-precision=3]
        S[table-format=+1.4,round-mode=figures,round-precision=3]
|
        S[table-format=1.1,round-mode=figures,round-precision=2]
    }
    \toprule
    {$m$} & {$a_1^\textrm{s}$} & {$a_2^\textrm{s}$} & {RMSE} \\
    \midrule
    -2 &    0.2335312 &  -0.0388907 &  5.1240 \\
    -3 &    0.3905041 &  -0.0603525 &  4.2155 \\
    -4 &    0.5592308 &  -0.0897588 &  4.1555 \\
    -5 &    0.7210748 &  -0.1173991 &  4.5055 \\
    {($-6$)} & {(\num{0.898})} & {(\num{-0.187})} & {(\num{5.5})} \\
    \bottomrule
    \end{tabular}
\end{table}

\begin{table}[htbp]
    \centering
    \caption{Same as Tab.~\ref{tab:fit_eps_c_sigma0_inert_u} (unstable branch, inertial frame, fit to Eq.~\eqref{eq:model_sigma0}) but for sequences of constant baryon mass.}
    \label{tab:fit_Mo_sigma0_inert_u}
    \sisetup{
        table-number-alignment=center,
        separate-uncertainty = true,
        detect-all
    }
    \begin{tabular}{c
        |
        S[table-format=+1.4,round-mode=figures,round-precision=3]
        S[table-format=+1.5,round-mode=figures,round-precision=3]
        |
        S[table-format=1.1,round-mode=figures,round-precision=2]
        |
        S[table-format=+1.4,round-mode=figures,round-precision=3]
    }
    \toprule
    {$m$} & {$a_1^\textrm{u}$} & {$a_2^\textrm{u}$} & {RMSE} & {$\Omega_\mathrm{n}/\sigma_0$} \\
    \midrule
    2 &   -0.1824431 &  -0.0399081 &   5.2098398 &  3.2172 \\
    3 &   -0.3366407 &  -0.0705783 &   5.1125333 &  2.0712 \\
    4 &   -0.4739115 &  -0.1126090 &   5.6393003 &  1.5438 \\
    5 &   -0.6279241 &  -0.1503598 &   6.2156009 &  1.2302 \\
    {($6$)} & {(\num{-0.779})} & {(\num{-0.229})} & {(\num{8.3})} & {(\num{0.994})} \\
    \bottomrule
    \end{tabular}
\end{table}

\begin{table}[htbp]
    \centering
    \caption{Same as Tab.~\ref{tab:fit_eps_c_sigma0_inert_s} (stable branch, inertial frame, fit to Eq.~\eqref{eq:model_sigma0}) but for sequences of constant baryon mass.}
    \label{tab:fit_Mo_sigma0_inert_s}
    \sisetup{
        table-number-alignment=center,
        separate-uncertainty = true,
        detect-all
    }
    \begin{tabular}{
        S[table-format=+1]
        |
        S[table-format=+1.4,round-mode=figures,round-precision=3]
        S[table-format=+1.4,round-mode=figures,round-precision=3]
        |
        S[table-format=1.1,round-mode=figures,round-precision=2]
    }
    \toprule
    {$m$} & {$a_1^\textrm{s}$} & {$a_2^\textrm{s}$} & {RMSE} \\
    \midrule
    -2 &    0.2260501 &  -0.0325848 &  5.5241 \\
    -3 &    0.3797561 &  -0.0524954 &  4.9030 \\
    -4 &    0.5500919 &  -0.0805310 &  4.6200 \\
    -5 &    0.7124776 &  -0.1074056 &  4.8420 \\
    {($-6$)} & {(\num{0.860})} & {(\num{-0.161})} & {(\num{6.7})} \\
    \bottomrule
    \end{tabular}
\end{table}

\section{Additional fitting functions for comoving-frame frequencies as a function of \texorpdfstring{$\Omega/\Omega_K$}{Omega/OmegaK}}
\label{app:fit-OmegaK}

In Sec.~\ref{ssec:OmegaK}, we analysed the behaviour of the $f$-mode in the comoving frame for sequences of constant baryon mass and presented the corresponding fits.

Here, we extend those results by providing the coefficients obtained for sequences of fixed central energy density (\cref{tab:fit_eps_c_OmegaK_comov_u,tab:fit_eps_c_OmegaK_comov_s}, for the unstable and stable branches, respectively) as well as for sequences of fixed gravitational mass (\cref{tab:fit_M_OmegaK_comov_u,tab:fit_M_OmegaK_comov_s}). The tables follow the same layout as those in the main text, and all fits employ the quadratic model in $\Omega/\Omega_K$ given in Eq.~\eqref{eq:model_OmegaK}. As before, only data with $0 \le \Omega/\Omega_K \le 0.9$ are used. Very close to the Kepler limit, the data show both a substantially larger EoS-dependent spread and a relatively sharp change in the slope of the frequency curve, neither of which is captured well by a simple quadratic fit. The reported coefficients are therefore intended for use within the range $\Omega/\Omega_K \le 0.9$.

\begin{table}[htbp]
    \centering
    \caption{Same as \cref{tab:fit_Mo_OmegaK_comov_u} (unstable branch, comoving frame, fit to Eq.~\eqref{eq:model_OmegaK}), but for sequences of constant central energy density. Only data up to $\Omega/\Omega_K = 0.9$ have been fitted.}
    \label{tab:fit_eps_c_OmegaK_comov_u}
    \sisetup{
        table-number-alignment=center,
        separate-uncertainty = true,
        detect-all
    }
    \begin{tabular}{
        S[table-format=+1]
        |
        S[table-format=+1.3,round-mode=figures,round-precision=3]
        S[table-format=+1.3,round-mode=figures,round-precision=3]
        S[table-format=1.1,round-mode=figures,round-precision=2]}
    \toprule
    {$m$} & {$b_1^\textrm{u}$} & {$b_2^\textrm{u}$} & {RMSE} \\
    \midrule
    2 &    0.4558405 &  -0.3956903 &   2.7110343 \\
    3 &    0.3757816 &  -0.4582459 &   2.4961380 \\
    4 &    0.3395780 &  -0.4955142 &   2.5152471 \\
    5 &    0.3047370 &  -0.4973675 &   2.0174052 \\
    {($6$)} & {(\num{0.287})} & {(\num{-0.512})} & {(\num{1.4})} \\
    \bottomrule
    \end{tabular}
\end{table}

\begin{table}[htbp]
    \centering
    \caption{Same as \cref{tab:fit_Mo_OmegaK_comov_s} (stable branch, comoving frame, fit to Eq.~\eqref{eq:model_OmegaK}), but for sequences of constant central energy density. Only data up to $\Omega/\Omega_K = 0.9$ have been fitted.}
    \label{tab:fit_eps_c_OmegaK_comov_s}
    \sisetup{
        table-number-alignment=center,
        separate-uncertainty = true,
        detect-all
    }
    \begin{tabular}{
        S[table-format=+1]
        |
        S[table-format=+1.3,round-mode=figures,round-precision=3]
        S[table-format=+1.3,round-mode=figures,round-precision=3]
        S[table-format=1.1,round-mode=figures,round-precision=2]}
    \toprule
    {$m$} & {$b_1^\textrm{s}$} & {$b_2^\textrm{s}$} & {RMSE} \\
    \midrule
    -2 &   -0.3954065 &  -0.3067163 &  2.0647 \\
    -3 &   -0.2540699 &  -0.3821174 &  1.3644 \\
    -4 &   -0.2099270 &  -0.3967031 &  1.3504 \\
    -5 &   -0.1804853 &  -0.3988995 &  1.1291 \\
    {($-6$)} & {(\num{-0.123})} & {(\num{-0.452})} & {(\num{0.66})} \\
    \bottomrule
    \end{tabular}
\end{table}

\begin{table}[htbp]
    \centering
    \caption{Same as \cref{tab:fit_Mo_OmegaK_comov_u} (unstable branch, comoving frame, fit to Eq.~\eqref{eq:model_OmegaK}), but for sequences of constant gravitational mass. Only data up to $\Omega/\Omega_K = 0.9$ have been fitted.}
    \label{tab:fit_M_OmegaK_comov_u}
    \sisetup{
        table-number-alignment=center,
        separate-uncertainty = true,
        detect-all
    }
    \begin{tabular}{
        S[table-format=+1]
        |
        S[table-format=+1.3,round-mode=figures,round-precision=3]
        S[table-format=+1.3,round-mode=figures,round-precision=3]
        S[table-format=1.1,round-mode=figures,round-precision=2]}
    \toprule
    {$m$} & {$b_1^\textrm{u}$} & {$b_2^\textrm{u}$} & {RMSE} \\
    \midrule
    2 &    0.4063232 &  -0.3473076 &   2.7345902 \\
    3 &    0.3300677 &  -0.3904293 &   2.0532304 \\
    4 &    0.2951174 &  -0.4181350 &   1.7700905 \\
    5 &    0.2646617 &  -0.4299925 &   1.8181395 \\
    {($6$)} & {(\num{0.270})} & {(\num{-0.495})} & {(\num{2.3})} \\
    \bottomrule
    \end{tabular}
\end{table}

\begin{table}[htbp]
    \centering
    \caption{Same as \cref{tab:fit_Mo_OmegaK_comov_s} (stable branch, comoving frame, fit to Eq.~\eqref{eq:model_OmegaK}), but for sequences of constant gravitational mass. Only data up to $\Omega/\Omega_K = 0.9$ have been fitted.}
    \label{tab:fit_M_OmegaK_comov_s}
    \sisetup{
        table-number-alignment=center,
        separate-uncertainty = true,
        detect-all
    }
    \begin{tabular}{
        S[table-format=+1]
        |
        S[table-format=+1.3,round-mode=figures,round-precision=3]
        S[table-format=+1.3,round-mode=figures,round-precision=3]
        S[table-format=1.1,round-mode=figures,round-precision=2]}
    \toprule
    {$m$} & {$b_1^\textrm{s}$} & {$b_2^\textrm{s}$} & {RMSE} \\
    \midrule
    -2 &   -0.3087648 &  -0.3922047 &  1.1854 \\
    -3 &   -0.2163872 &  -0.3836420 &  0.9841 \\
    -4 &   -0.1669288 &  -0.3976965 &  0.8241 \\
    -5 &   -0.1325694 &  -0.4107632 &  0.9694 \\
    {($-6$)} & {(\num{-0.0949})} & {(\num{-0.445})} & {(\num{1.0})} \\
    \bottomrule
    \end{tabular}
\end{table}

\section{Additional fitting functions for inertial-frame frequencies as a function of \texorpdfstring{$T/|W|$}{T/|W|}}
\label{app:fit-TW_inert}

Here, we list fitting coefficients for the $f$-mode frequency in the inertial frame as a function of $T/|W|$. We discussed those fits in Sec.~\ref{ssec:TW_inert} for sequences of constant baryon mass. For sequences of constant central energy density, the corresponding coefficients are provided in \cref{tab:fit_eps_c_TW_inert_u,tab:fit_eps_c_TW_inert_s} (for the unstable and stable branches, respectively), and those for sequences of constant gravitational mass, they are provided in \cref{tab:fit_M_TW_inert_u,tab:fit_M_TW_inert_s}. The tables follow the same layout as those in the main text and all fits employ the quadratic fit given in Eq.~\eqref{eq:model_TW}.

\begin{figure}
    \centering
    \includegraphics[width=1\linewidth]{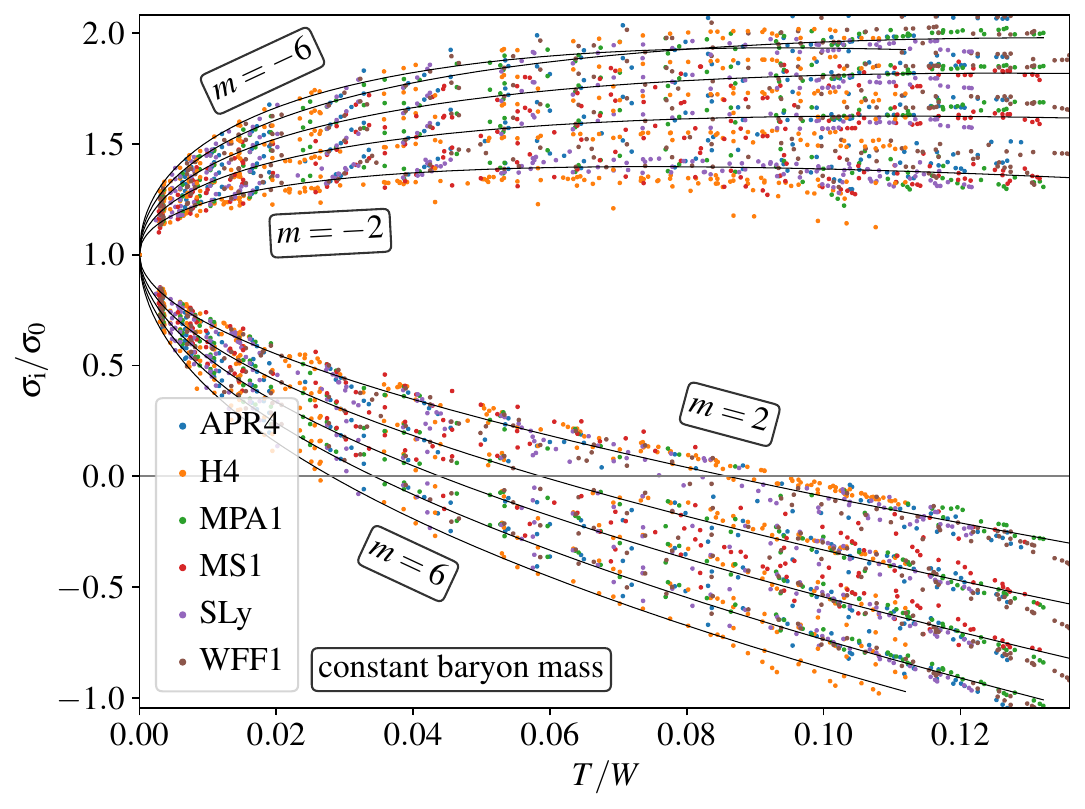}
    \caption{Universal relations for $f$-mode frequencies along sequences of constant baryon mass as observed in the inertial frame; data are shown for $|m| = 2, 3, 4, 5, 6$, comprising a total of 3944 frequency points. For most $m$, the fits display a broadly similar curvature and remain well separated, with a modest decrease in spacing toward higher $|m|$. A notable exception is the stable branch for $m = -6$, which exhibits a distinctly different slope and intersects one of the neighboring fits. This reduced regularity is due to the limited number of data points and suggests that the $m = -6$ fit on the stable branch should be used with some caution.}
    \label{fig:Mo_TW_inert}
\end{figure}

In Figure~\ref{fig:Mo_TW_inert}, we also show the same graph as in Fig.~\ref{fig:Mo_TW_inert_lm2}, but now including all values of $m$. In this parametrisation, the scatter clouds for individual $m$ values cannot be distinctly separated. Nevertheless, the quadratic fits based on Eq.~\eqref{eq:model_TW} remain well separated and appear largely ``parallel''. The spacing between the fits decreases slightly toward larger $|m|$, which is consistent with the frequencies being extracted in a reliable manner. The only exception is the case $m=-6$, whose fit shows noticeably stronger curvature and intersects the adjacent fit. As noted in Sec.~\ref{sec:results}, the data for $|m|=6$ exist only for EoS H4, and the corresponding coefficients should be regarded as indicative.

\begin{table}[htbp]
    \centering
    \caption{Same as Tab.~\ref{tab:fit_Mo_TW_inert_u} but for sequences of constant central energy density.}
    \label{tab:fit_eps_c_TW_inert_u}
    \sisetup{
        table-number-alignment=center,
        separate-uncertainty = true,
        detect-all
    }
    \begin{tabular}{
        c
        |
        S[table-format=+1.2,round-mode=figures,round-precision=3]
        S[table-format=+1.2,round-mode=figures,round-precision=3]
        |
        S[table-format=1.1,round-mode=figures,round-precision=2]
        |
        S[table-format=+1.4,round-mode=figures,round-precision=2]
    }
    \toprule
    {$m$} & {$g_1^\textrm{u}$} & {$g_2^\textrm{u}$} & {RMSE} & {$(T/|W|)_0$} \\
    \midrule
    2 &   -2.7960295 &  -2.7712751 &   6.5532200 &  0.0784 \\
    3 &   -3.6094104 &  -3.1106191 &   7.9590062 &  0.0534 \\
    4 &   -4.3851430 &  -3.0079477 &   8.6503714 &  0.0402 \\
    5 &   -5.0834863 &  -2.7658546 &   8.2976907 &  0.0321 \\
    {($6$)} & {(\num{-5.69})} & {(\num{-3.40})} & {(\num{7.7})} & {(\num{0.026})} \\
    \bottomrule
    \end{tabular}
\end{table}

\begin{table}[htbp]
    \centering
    \caption{Same as Tab.~\ref{tab:fit_Mo_TW_inert_s} but for sequences of constant central energy density.}
    \label{tab:fit_eps_c_TW_inert_s}
    \sisetup{
        table-number-alignment=center,
        separate-uncertainty = true,
        detect-all
    }
    \begin{tabular}{
        c
        |
        S[table-format=+1.2,round-mode=figures,round-precision=3]
        S[table-format=+1.2,round-mode=figures,round-precision=3]
        |
        S[table-format=1.1,round-mode=figures,round-precision=2]
    }
    \toprule
    {$m$} & {$g_1^\textrm{s}$} & {$g_2^\textrm{s}$} & {RMSE} \\
    \midrule
    -2 &    2.9276210 &  -3.4110773 &  8.5369 \\
    -3 &    4.0555160 &  -4.7746245 &  6.3883 \\
    -4 &    4.7947928 &  -5.2412202 &  6.3921 \\
    -5 &    5.4576730 &  -5.6441431 &  6.0612 \\
    {($-6$)} & {(\num{6.30})} & {(\num{-7.02})} & {(\num{3.3})} \\
    \bottomrule
    \end{tabular}
\end{table}

\begin{table}[htbp]
    \centering
    \caption{Same as Tab.~\ref{tab:fit_Mo_TW_inert_u} but for sequences of constant gravitational mass.}
    \label{tab:fit_M_TW_inert_u}
    \sisetup{
        table-number-alignment=center,
        separate-uncertainty = true,
        detect-all
    }
    \begin{tabular}{
        c
        |
        S[table-format=+1.2,round-mode=figures,round-precision=3]
        S[table-format=+1.3,round-mode=figures,round-precision=3]
        |
        S[table-format=1.1,round-mode=figures,round-precision=2]
        |
        S[table-format=+1.4,round-mode=figures,round-precision=2]
    }
    \toprule
    {$m$} & {$g_1^\textrm{u}$} & {$g_2^\textrm{u}$} & {RMSE} & {$(T/|W|)_0$} \\
    \midrule
    2 &   -2.9353974 &  -1.2770519 &   3.4449837 &  0.0907 \\
    3 &   -3.8374860 &  -0.9775952 &   3.4075368 &  0.0602 \\
    4 &   -4.5238134 &  -0.9909181 &   3.5077305 &  0.0446 \\
    5 &   -5.1995490 &  -0.7818083 &   2.6228657 &  0.0350 \\
    {($6$)} & {(\num{-6.02})} & {(\num{0.389})} & {(\num{3.1})} & {(\num{0.028})} \\
    \bottomrule
    \end{tabular}
\end{table}

\begin{table}[htbp]
    \centering
    \caption{Same as Tab.~\ref{tab:fit_Mo_TW_inert_s} but for sequences of constant gravitational mass.}
    \label{tab:fit_M_TW_inert_s}
    \sisetup{
        table-number-alignment=center,
        separate-uncertainty = true,
        detect-all
    }
    \begin{tabular}{
        c
        |
        S[table-format=+1.2,round-mode=figures,round-precision=3]
        S[table-format=+2.2,round-mode=figures,round-precision=3]
        |
        S[table-format=1.1,round-mode=figures,round-precision=2]
    }
    \toprule
    {$m$} & {$g_1^\textrm{s}$} & {$g_2^\textrm{s}$} & {RMSE} \\
    \midrule
    -2 &    2.9349755  &  -5.8908416 &  5.0059 \\
    -3 &    3.8045884  &  -6.0645456 &  5.0163 \\
    -4 &    4.6264522  &  -6.8508127 &  5.3211 \\
    -5 &    5.3083570  &  -7.4787410 &  6.0826 \\
    {($-6$)} & {(\num{6.21})} & {(\num{-10.3})} & {(\num{6.4})} \\
    \bottomrule
    \end{tabular}
\end{table}

\section{Additional fitting functions for comoving-frame frequencies as a function of \texorpdfstring{$T/|W|$}{T/|W|}}
\label{app:fit-TW_comov}

Here, we list fitting coefficients for the $f$-mode frequency in the comoving frame as a function of $T/|W|$. We discussed those fits in Sec.~\ref{ssec:TW_comov} for sequences of constant baryon mass. For sequences of constant central energy density, the corresponding coefficients are provided in \cref{tab:fit_eps_c_TW_comov_s} (for the stable branches only), and those for sequences of constant gravitational mass, they are provided in \cref{tab:fit_M_TW_comov_s}. The tables follow the same layout as those in the main text and all fits employ the quadratic fit given in Eq.~\eqref{eq:model_TW}.

\begin{table}[htbp]
    \centering
    \caption{Same as \cref{tab:fit_Mo_TW_comov_s} but sequences of constant central energy density.}
    \label{tab:fit_eps_c_TW_comov_s}
    \sisetup{
        table-number-alignment=center,
        separate-uncertainty = true,
        detect-all
    }
    \begin{tabular}{
        c
        |
        S[table-format=+1.2,round-mode=figures,round-precision=3]
        S[table-format=+1.2,round-mode=figures,round-precision=3]
        |
        S[table-format=1.1,round-mode=figures,round-precision=2]
    }
    \toprule
    {$m$} & {$g_1^\textrm{s}$} & {$g_2^\textrm{s}$} & {RMSE} \\
    \midrule
    -2 &   -1.4782064 &  -1.7003662 &  4.9030 \\
    -3 &   -1.0263408 &  -2.4174652 &  1.9520 \\
    -4 &   -0.8889867 &  -2.5610659 &  1.7331 \\
    -5 &   -0.7812375 &  -2.7176129 &  1.9791 \\
   {($-6$)} &  {(\num{-0.6010991})} &  {(\num{-3.7163121})} & {(\num{1.8551})} \\
    \bottomrule
    \end{tabular}
\end{table}

\begin{table}[htbp]
    \centering
    \caption{Same as \cref{tab:fit_Mo_TW_comov_s} but sequences of constant gravitational mass.}
    \label{tab:fit_M_TW_comov_s}
    \sisetup{
        table-number-alignment=center,
        separate-uncertainty = true,
        detect-all
    }
    \begin{tabular}{
        c
        |
        S[table-format=+1.2,round-mode=figures,round-precision=3]
        S[table-format=+1.2,round-mode=figures,round-precision=3]
        |
        S[table-format=1.1,round-mode=figures,round-precision=2]
    }
    \toprule
    {$m$} & {$g_1^\textrm{s}$} & {$g_2^\textrm{s}$} & {RMSE} \\
    \midrule
    -2 &   -1.5207201 &  -2.4915289 &  2.7061 \\
    -3 &   -1.2160666 &  -2.2327200 &  1.8588 \\
    -4 &   -1.0138719 &  -2.5027997 &  1.8569 \\
    -5 &   -0.8952564 &  -2.6941855 &  2.1889 \\
    {($-6$)} &   {(\num{-0.8518513})} &  {(\num{-3.2186569})} &  {(\num{2.0549})} \\
    \bottomrule
    \end{tabular}
\end{table}

\newpage

\end{document}